\documentclass[11pt, a4paper, copyright, goog]{google}

\usepackage[numbers, sort&compress]{natbib}

\usepackage{ifthen}
\usepackage{makecell}
\usepackage{nicefrac}
\usepackage[most]{tcolorbox}
\usepackage{ragged2e}
\usepackage{setspace}
\usepackage{subcaption}
\usepackage{upquote}
\usepackage{float}
\usepackage{listings}
\usepackage{multirow}
\usepackage{threeparttable}
\usepackage{array}
\usepackage{placeins}

\usepackage{tikz}
\usetikzlibrary{arrows.meta, positioning, fit, backgrounds, calc, shapes.geometric}

\titlespacing*{\section}{0pc}{2.76ex plus 3.7pt minus 2.8pt}{4.6pt}
\titlespacing*{\subsection}{0pc}{2.3ex plus 2.76pt minus 1.84pt}{1.84pt}
\titlespacing*{\subsubsection}{0pc}{1.84ex plus 2.3pt minus 1.4pt}{1.84pt}

\newcommand{\jb}{\textsc{JAXBench}}
\newcommand{\lone}{\textsc{JAXBench}}
\newcommand{\ltwo}{\textsc{PallasBench}}
\newcommand{\code}[1]{\texttt{#1}}
\newcommand{\x}{$\times$}
\definecolor{jbblue}{RGB}{37,99,180}
\definecolor{jbred}{RGB}{180,52,47}
\definecolor{jbgreen}{RGB}{46,125,50}
\definecolor{jbpurple}{RGB}{107,70,193}
\definecolor{tcfill}{RGB}{226,236,250}
\definecolor{scfill}{RGB}{252,230,226}
\definecolor{hbmfill}{RGB}{235,235,235}
\definecolor{xlafill}{RGB}{232,245,233}

\newcolumntype{L}[1]{>{\raggedright\arraybackslash}p{#1}}
\newcolumntype{C}[1]{>{\centering\arraybackslash}p{#1}}
\newcolumntype{R}[1]{>{\raggedleft\arraybackslash}p{#1}}

\paperurl{}
\renewcommand{\today}{}

\uselogo{}

\title{\ltwo{}: Can Agents Beat Expert TPU Kernels?}

\correspondingauthor{sethusankaran@google.com}

\author[1, *]{Cathy Gao} 
\author[1, *]{Nina Cai}
\author[1]{Shangkun Wang}
\author[1]{Yuxuan Chen}
\author[1]{George Vanica}
\author[1]{Deepak Patil}
\author[1]{Andi Gavrilescu}
\author[1]{Sethu Sankaran}

\affil[*]{Equal contributions}
\affil[1]{Google}

\begin{abstract}
\vspace{-1.2em}
{\normalfont\mdseries\noindent Code: \url{https://github.com/AI-Hypercomputer/accelerator-agents/tree/main/JAXBench}}\\[1.2em]
\jb{} established a TPU-native benchmark for autonomous kernel optimization in which agents rewrite XLA-compiled JAX workloads as Pallas kernels. Its headline result was double-edged: conditioned on curated TPU documentation, agents beat XLA on 48 of 50 workloads, yet on the eight workloads with hand-tuned Pallas references they recovered only about 77\% of the expert speedup and produced no correct kernel at all for paged and ragged attention. We present \ltwo{}, which raises the bar from the compiler to the expert. The baseline of every \ltwo{} task is a production Pallas kernel, and the task is to beat it. \ltwo{} comprises 23 workloads with 84 input configurations. The eight hand-tuned kernels of \lone{} are promoted to baselines, and 15 new operators are drawn from the frontier of TPU inference: the DeepSeek-V4 long-context stack (compressed sparse attention with SparseCore top-$k$ retrieval and gather, heavily compressed attention, masked-dense MLA, sliding-window MLA with in-kernel cache insertion, the KV compressor, and manifold-constrained hyper-connections), ragged paged attention~v3 and its batched variant, FP4$\times$FP8 grouped matmul for expert-parallel MoE, SparseCore ragged gather, Gated DeltaNet prefill and decode kernels, a vocabulary-chunked fused linear--cross-entropy, and FP8 splash attention. The \ltwo{} baselines span 42K lines of expert kernel code and exercise the SparseCore, sub-byte packed formats, stateful in-place caches, scalar-prefetched metadata, hand-rolled DMA pipelines, and multi-kernel dispatch. A candidate must be correct on every declared configuration, from single-token decode to 8K-token chunked prefill, before any speedup counts. We describe the construction, interface, characterization, and evaluation protocol of \ltwo{}, catalogue the headroom that remains in each expert kernel, and release the suite and harness. Evaluating a general-purpose coding agent (Antigravity with Gemini Argon) alone and inside the MaxKernel optimization loop, we find that the agent alone returns correct kernels on 22 of 23 workloads but beats the expert on only 10 (floored geomean 1.23\x{}), whereas the same agent inside MaxKernel is correct on all 23, beats the expert on 19, and reaches 1.67\x{}, with the largest gains on the workloads where the catalogue names algorithmic or wrapper-level slack.
\end{abstract}

\begin{document}

\maketitle

\section{Introduction}
\label{sec:intro}

Benchmarks for LLM-driven kernel optimization have, so far, asked one question: can a model beat the compiler? KernelBench~\cite{ouyang2025kernelbench} measures speedup over PyTorch eager and \code{torch.compile}, TritonBench~\cite{li2025tritonbench} and MultiKernelBench~\cite{wen2025multikernelbench} measure speedup over framework baselines, and \jb{}~\cite{tschand2026jaxbench} measures speedup over XLA on TPU v6e. The compiler is the right first opponent. It is reproducible, it is what practitioners run by default, and beating it is a necessary condition for an agent to be useful. But it is not the opponent that determines whether autonomous kernel engineering changes how accelerators are programmed. That opponent is the human expert: the kernel author who writes the paged-attention or grouped-matmul kernel that a serving stack actually ships. In \lone{}, where eight hand-tuned Tokamax kernels~\cite{tokamax2024} were available as an aspirational upper bound, the best agent configuration recovered roughly 77\% of the expert geomean, and no method produced a correct Pallas kernel for the paged- and ragged-attention operators where hand-written DMA scheduling matters most~\cite{tschand2026jaxbench}.

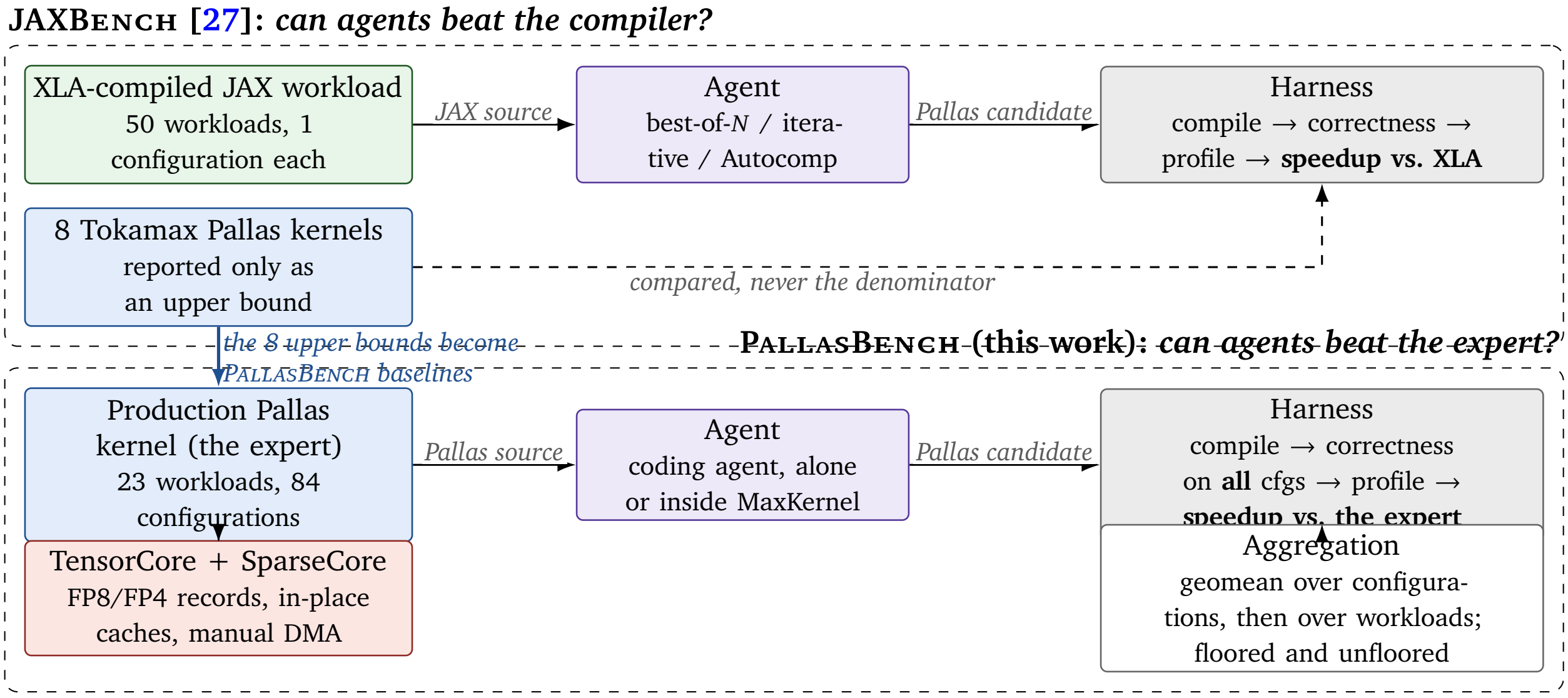
\begin{figure*}[!tp]
    \centering
    \resizebox{\linewidth}{!}{
\begin{tikzpicture}[
  font=\footnotesize,
  box/.style={draw, rounded corners=2pt, align=center, minimum height=9.5mm, inner sep=3pt, line width=0.5pt},
  xla/.style={box, fill=xlafill, draw=jbgreen!70!black},
  expert/.style={box, fill=tcfill, draw=jbblue!80!black},
  agent/.style={box, fill=jbpurple!12, draw=jbpurple!80!black},
  harness/.style={box, fill=hbmfill, draw=black!60},
  sc/.style={box, fill=scfill, draw=jbred!80!black},
  arrow/.style={-{Latex[length=2mm]}, line width=0.6pt},
  darrow/.style={-{Latex[length=2mm]}, line width=0.6pt, dashed},
  lbl/.style={font=\scriptsize\itshape, text=black!65, align=center, fill=white, inner sep=1pt},
  panel/.style={draw, rounded corners=4pt, dashed, line width=0.4pt, inner xsep=6pt, inner ysep=6pt},
  ptitle/.style={anchor=south west, font=\small\bfseries, inner sep=1pt},
]

\node[xla, text width=40mm] (l1base) at (0,0) {XLA-compiled JAX workload\\\scriptsize 50 workloads, 1 configuration each};
\node[agent, text width=34mm] (l1agent) at (5.7,0) {Agent\\\scriptsize best-of-$N$ / iterative / Autocomp};
\node[harness, text width=46mm] (l1harness) at (12.0,0) {Harness\\\scriptsize compile $\to$ correctness $\to$ profile $\to$ \textbf{speedup vs.\ XLA}};
\node[expert, text width=40mm] (l1ub) at (0,-1.55) {8 Tokamax Pallas kernels\\\scriptsize reported only as an upper bound};

\draw[arrow] (l1base) -- node[above, lbl] {JAX source} (l1agent);
\draw[arrow] (l1agent) -- node[above, lbl] {Pallas candidate} (l1harness);
\draw[darrow] (l1ub.east) -| node[pos=0.22, below, lbl] {compared, never the denominator} (l1harness.south);

\begin{scope}[on background layer]
  \node[panel, fit=(l1base) (l1agent) (l1harness) (l1ub)] (p1) {};
\end{scope}
\node[ptitle] at ($(p1.north west)+(0,0.04)$) {\lone{}~\cite{tschand2026jaxbench}: \textit{can agents beat the compiler?}};

\node[expert, text width=40mm] (l2base) at (0,-3.7) {Production Pallas kernel (the expert)\\\scriptsize 23 workloads, 84 configurations};
\node[agent, text width=34mm] (l2agent) at (5.7,-3.7) {Agent\\\scriptsize coding agent, alone or inside MaxKernel};
\node[harness, text width=46mm] (l2harness) at (12.0,-3.7) {Harness\\\scriptsize compile $\to$ correctness on \textbf{all} cfgs $\to$ profile $\to$ \textbf{speedup vs.\ the expert}};
\node[sc, text width=40mm] (l2hw) at (0,-5.15) {TensorCore + SparseCore\\\scriptsize FP8/FP4 records, in-place caches, manual DMA};
\node[harness, text width=46mm, fill=white] (l2out) at (12.0,-5.15) {Aggregation\\\scriptsize geomean over configurations, then over workloads; floored and unfloored};

\draw[arrow] (l2base) -- node[above, lbl] {Pallas source} (l2agent);
\draw[arrow] (l2agent) -- node[above, lbl] {Pallas candidate} (l2harness);
\draw[arrow] (l2harness) -- (l2out);
\draw[darrow] (l2hw) -- (l2base);

\begin{scope}[on background layer]
  \node[panel, fit=(l2base) (l2agent) (l2harness) (l2hw) (l2out)] (p2) {};
\end{scope}
\node[ptitle, anchor=south east] at ($(p2.north east)+(0,0.04)$) {\ltwo{} (this work): \textit{can agents beat the expert?}};

\draw[arrow, jbblue!80!black, line width=1pt] (l1ub.south) -- node[right, lbl, text=jbblue!80!black, fill=none, align=left] {the 8 upper bounds become\\\ltwo{} baselines} (l2base.north);

\end{tikzpicture}}
    \caption{\textbf{From \lone{} to \ltwo{}.} \lone{} (left) starts from an XLA-compiled JAX workload with one input configuration and asks the agent to beat the compiler; eight Tokamax kernels serve only as an upper bound. \ltwo{} (right) starts from a production Pallas kernel, the expert, and asks the agent to beat it. Candidates are compiled, checked for correctness on every declared input configuration (84 across 23 workloads), and timed device-side with \code{jax.profiler}; speedup is reported relative to the expert kernel. \ltwo{} baselines run on both the TensorCore and the SparseCore and include stateful in-place KV caches.}
    \label{fig:overview}
\end{figure*}

This gap motivates \ltwo{}. \ltwo{} preserves the evaluation framework of \lone{} while elevating the baseline from the compiler to the expert. Every \ltwo{} workload ships a production Pallas kernel as its \emph{baseline}, and speedup of the agent-optimized kernel is measured against that baseline. There is no separate upper bound because the baseline is the expert. To ensure the evaluation reflects real-world serving demands, the benchmark targets the current frontier of TPU inference: 15 of the 23 operators are drawn from the current frontier of TPU inference, including the complete attention stack of DeepSeek-V4~\cite{deepseek2026v4}, the ragged paged attention kernels of the vLLM TPU backend~\cite{jiang2026ragged, vllm_tpu_inference}, a quantized grouped matmul for expert-parallel mixture-of-experts, Gated DeltaNet kernels for hybrid linear-attention models~\cite{yang2025gated, qwen2025qwen3next}, and the fused linear--cross-entropy of Tokamax. The remaining eight are the hand-tuned \lone{} references, now promoted from upper bound to baseline.

Three properties distinguish \ltwo{} from its predecessor and from GPU benchmarks. First, the baselines are long and intricate. The 23 \ltwo{} kernels total 42{,}325 lines of Pallas, ranging from a 152-line tiled matmul to an 8{,}903-line ragged paged attention kernel with three case-specialized code paths. Second, \ltwo{} exercises TPU hardware and programming-model features that \lone{} did not. Four workloads run on the SparseCore~\cite{jouppi2023tpuv4, jax_pallas_sparsecore} via \code{jax.experimental.\allowbreak pallas.tpu\_sc}, eight manipulate packed or sub-16-bit storage (FP8 e4m3 records with e8m0 block scales, FP4 e2m1 weights, byte-split bf16), seven update caller-owned caches or recurrent states in place through \code{input\_\allowbreak output\_aliases}, seven dispatch more than one kernel per call, and 15 drive their own asynchronous DMA pipelines with semaphore bookkeeping carried across grid steps in SMEM. Third, correctness is gated across multiple input configurations and serving regimes rather than specializing to a single shape. Fifteen workloads declare between two and eight named configurations that span pure decode, chunked prefill, and mixed batches across DeepSeek-V4, Llama-3.1, Gemma-2, and Qwen3 dimensions. Candidates must maintain correctness across every declared configuration, and overall speedup is measured as the geometric mean across all shapes—selecting a candidate only if it improves aggregate performance across the full configuration suite. This prevents kernels from overfitting to single-shape benchmarks and ensures the performance gains reflect real serving workloads.

\ltwo{} is more challenging by construction, and we expect speedups near 1.0\x{} to be the honest reflection of production reality for many tasks. A benchmark whose baseline is already near the roofline (the 8192\x8192\x28672 GEMM) separates agents that understand where the remaining headroom is from agents that merely know how to write a correct kernel, and a benchmark whose baseline leaves identifiable slack (a splash-attention wrapper that materializes a 512\,MiB key/value repeat, a grouped matmul that pads a third of its output tiles, a recurrent Gated DeltaNet that never uses the chunked algorithm) tests whether agents can spot the same opportunities an expert reviewer would. Section~\ref{sec:headroom} catalogues this headroom per kernel so that results can be interpreted against it.

Our contributions are as follows.
\begin{enumerate}
\item \textbf{An expert-baselined TPU kernel benchmark.} \ltwo{} comprises 23 workloads and 84 input configurations whose baselines are production Pallas kernels from the upstream JAX Pallas ops library~\cite{jax_pallas_ops}, Tokamax~\cite{tokamax2024}, and the vLLM TPU backend~\cite{vllm_tpu_inference}. Fifteen operators are new and target the DeepSeek-V4 inference stack, ragged paged attention~v3, quantized MoE, SparseCore gather, Gated DeltaNet, and fused linear--cross-entropy (Section~\ref{sec:workloads}).
\item \textbf{A multi-configuration, state-aware evaluation protocol.} Correctness is gated on every declared configuration, order-free outputs (top-$k$ index sets) are compared as sets, tuple outputs that include aliased caches are checked element-wise, and speedup is aggregated across configurations and workloads with explicit floored and unfloored variants (Section~\ref{sec:eval}).
\item \textbf{A characterization of what makes expert kernels hard to beat.} We characterize all 84 configurations on the v6e roofline axes, tabulate the programming-model features each baseline uses, and document the specific inefficiencies that remain in each expert kernel, giving a per-task prior on attainable speedup (Sections~\ref{sec:characterization} and~\ref{sec:headroom}).
\item \textbf{Agent results.} We evaluate a general-purpose coding agent, Antigravity with Gemini Argon, both on its own and inside the MaxKernel optimization loop, whose plan--implement--compile--test--autotune--profile algorithm we describe (Section~\ref{sec:maxkernel}), and report per workload, per family, and per feature where each configuration matches, beats, or fails to reproduce the expert kernels (Section~\ref{sec:results}).
\end{enumerate}

\FloatBarrier
\section{From \lone{} to \ltwo{}}
\label{sec:l1l2}

\lone{}~\cite{tschand2026jaxbench} contains 50 workloads: 17 production operators extracted from MaxText~\cite{maxtext2022} and 33 fused operator chains translated from KernelBench Level~2~\cite{ouyang2025kernelbench} and resized to saturate the v6e MXU. Every \lone{} workload is implemented in idiomatic JAX and compiled with XLA; this is the baseline. Eight of the 17 production operators additionally ship a hand-tuned Pallas kernel, which \lone{} reports as an upper bound but never as the denominator of a speedup. The \lone{} evaluation found that target-specific documentation matters more than model scale on the sparsely documented Pallas DSL, raising per-sample correctness from 5.8\% to 37.3\%, and that structured search converts correctness into performance, with Autocomp~\cite{hong2025autocomp} reaching 1.36\x{} geomean over XLA. On the eight hand-tuned kernels Autocomp reached 1.60\x{} against the experts' 2.08\x{}, exceeding the expert on two kernels but failing correctness on paged and ragged paged attention.

\ltwo{} keeps the harness, the timing methodology, the workload interface, and the TPU target of \lone{}, and changes four things (Table~\ref{tab:l1-vs-l2}).

\paragraph{The baseline is the expert.} Each \ltwo{} \code{baseline.py} is a production Pallas kernel; each of the agent's candidates are timed against it. The eight \lone{} \code{optimized.py} kernels become \ltwo{} baselines byte-for-byte, with the same autotuned block sizes. Of the 15 new workloads, 14 are Pallas kernels; the one exception, FP8 splash attention (65p), ships a block-tiled pure-\code{jnp} reference because no production Pallas kernel existed for it, and we flag it as the suite's one from-scratch task.

\paragraph{Correctness spans configurations.} \lone{} workloads expose a single \code{CONFIG}. Fifteen \ltwo{} workloads expose a \code{CONFIGS} dictionary of two to eight named shapes, and \code{create\_inputs(\allowbreak config=\ldots)} instantiates any of them. The task manifest enumerates every configuration, and a candidate must be numerically correct on all of them.

\paragraph{Hardware breadth.} \lone{} ran entirely on the TensorCore. \ltwo{} adds four SparseCore kernels, eight operators over FP8/FP4/byte-packed storage, and the stateful semantics of serving kernels: paged KV caches updated in place, recurrent states indexed by slot, and null-block conventions inherited from vLLM.

\paragraph{Scale of the reference code.} \lone{} baselines are tens to a few hundred lines of JAX. \ltwo{} baselines average 1{,}840 lines of Pallas, and the agent receives this code as its starting point rather than a high-level specification.

\begin{table}[!tbp]
\centering
\footnotesize
\setlength{\tabcolsep}{4pt}
\caption{\lone{} and \ltwo{} at a glance. Counts for \ltwo{} are derived from the released \code{baseline.py} files and task manifests.}
\label{tab:l1-vs-l2}
\begin{tabular}{@{}L{2.9cm} L{5.6cm} L{6.9cm}@{}}
\toprule
 & \textbf{\lone{}}~\cite{tschand2026jaxbench} & \textbf{\ltwo{} (this work)} \\
\midrule
Question & Can agents beat XLA? & Can agents beat the expert kernel? \\
Baseline & XLA-compiled idiomatic JAX & Production Pallas kernel (22/23) \\
Upper bound & 8 hand-tuned Tokamax kernels & None needed (baseline is the expert) \\
Workloads & 50 (17 production + 33 KernelBench) & 23 (8 promoted from \lone{} + 15 new) \\
Input configurations & 1 per workload (50) & 1--8 per workload (84) \\
Correctness gate & default shape & every declared configuration \\
Compute units & TensorCore & TensorCore + SparseCore (4 workloads) \\
Storage formats & bf16 & bf16, FP8 e4m3 + e8m0, FP4 e2m1, byte-packed bf16 \\
Stateful in-place outputs & 0 & 7 workloads (KV caches, recurrent states) \\
Kernel launches per call & 1 & 1--3 (7 workloads launch $>$1) \\
Baseline code size & tens--hundreds of lines & 152--8{,}903 lines; 42{,}325 total \\
Source model families & Llama-3.1, DeepSeek-V3, Mixtral, Mamba-2, AlphaFold2 & + DeepSeek-V4 Pro/Flash, Qwen3, Gemma-2, GDN hybrids \\
\bottomrule
\end{tabular}
\end{table}

\FloatBarrier
\section{Benchmark Construction}
\label{sec:workloads}

\subsection{Design Principles}

\paragraph{The baseline must be a kernel someone ships.} We do not write baselines. Every \ltwo{} baseline is imported from a kernel library that is used in production or in the serving stack of a production system: the upstream JAX Pallas TPU ops library~\cite{jax_pallas_ops} (seven workloads), Tokamax~\cite{tokamax2024} (one), and the kernels of the vLLM TPU backend, \code{tpu-inference}~\cite{vllm_tpu_inference}, and its DeepSeek-V4 and Gated DeltaNet integrations (fourteen). Each kernel is inlined into a self-contained \code{baseline.py} so that the agent sees, and may modify, every line that executes, with the exception of a handful of metadata utilities imported from the installed JAX package and marked ``not optimizable.''

\paragraph{Shapes come from the model, and so does the mix.} Every configuration carries the dimensions of a named model (Table~\ref{tab:catalogue}). For serving kernels, the batch composition is part of the shape. Ragged paged attention configurations fix the exact per-sequence query and KV lengths of a saturated continuous-batching step (48 single-token decodes plus seven 512-token chunked prefills and one 464-token remainder fill a 4096-token step for Llama-3.1-70B); DeepSeek-V4 configurations distinguish pure decode at batch 256 with 9216-token contexts from the first and last 1024-token chunk of a prefill; Gated DeltaNet configurations cover prefill-only, decode-only, and mixed batches with per-request state slots. Where an operator has sparsity structure, the structure is sampled the way the model produces it: top-$k$ indices are drawn without replacement from the causally visible compressed positions and $-1$-padded exactly as DeepSeek-V4's indexer emits them.

\paragraph{Correctness is defined by the expert.} The reference output is the baseline kernel's own output on the same inputs. This matters for several \ltwo{} operators whose semantics are not what a textbook formula would give: paged attention (6p) applies no softmax scale, MLA decode (3p) and all DeepSeek-V4 attention kernels use $\text{sm\_scale}=1$, sliding-window MLA (53p) returns \emph{unnormalized} accumulators together with the running $(\ell, m)$ statistics that downstream kernels merge, and the FP8 and FP4 operators round through the baseline's exact quantization path. The agent must match the kernel that ships, not an idealized operator.

\paragraph{Headroom is not guaranteed and is documented.} Unlike \lone{}, which sized problems so that optimization headroom was meaningful, \ltwo{} inherits the shapes and the kernels of production. Some baselines are within a few percent of the roofline; others leave slack that an expert reviewer would flag. We document both (Section~\ref{sec:headroom}) so that a 1.0\x{} result on the GEMM and a 1.0\x{} result on the recurrent Gated DeltaNet are not read as equivalent.

\subsection{Workload Families}

\ltwo{} groups its 23 workloads into four families (Table~\ref{tab:catalogue}; per-configuration dimensions are listed in Appendix~\ref{app:configs}).

\begin{table}[!tp]
\centering
\scriptsize
\setlength{\tabcolsep}{2.5pt}
\renewcommand{\arraystretch}{0.96}
\caption{The 23 \ltwo{} workloads. ``Cfg'' is the number of declared input configurations (baseline code sizes are listed in Table~\ref{tab:cfg-summary}). Provenance: \textsf{JAX} = \code{jax.experimental.pallas.ops.tpu}~\cite{jax_pallas_ops}; \textsf{TKX} = Tokamax~\cite{tokamax2024}; \textsf{vLLM} = vLLM TPU backend (\code{tpu-inference}) kernels and their DeepSeek-V4 / GDN integrations~\cite{vllm_tpu_inference}. Units: \textsf{TC} = TensorCore, \textsf{SC} = SparseCore. ``Bound'' is the dominant resource of the baseline at the default configuration, as determined from the kernel structure and problem size.}
\label{tab:catalogue}
\begin{tabular}{@{}L{0.55cm} L{5.35cm} L{3.7cm} L{0.8cm} C{0.45cm} L{2.5cm} L{1.25cm}@{}}
\toprule
\textbf{ID} & \textbf{Operator (what the kernel computes)} & \textbf{Model dims} & \textbf{Prov.} & \textbf{Cfg} & \textbf{Units / formats} & \textbf{Bound} \\
\midrule
\multicolumn{7}{@{}l}{\textcolor{jbblue}{\textbf{A. Carried-over expert kernels (the \lone{} hand-tuned references, now baselines)}}} \\
1p  & Causal multi-head flash attention fwd & Llama-3.1-70B (B4, S4096, H64, D128) & JAX & 1 & TC, bf16 & MXU \\
2p  & Causal GQA splash attention & Llama-3.1-405B (H$_q$128, H$_{kv}$8, S4096) & JAX & 1 & TC, bf16 & MXU \\
3p  & MLA ragged paged decode + cache insert & DeepSeek MLA (128 seqs, kv 9216, lat.\ 512) & vLLM & 1 & TC, bf16, paged, in-place & HBM \\
4p  & Causal GQA splash attention & Llama-3.1-70B (H$_q$64, H$_{kv}$8, S4096) & JAX & 1 & TC, bf16 & MXU \\
6p  & Paged decode attention & Llama-3.1-70B (64 seqs, 256 pages\x16) & JAX & 1 & TC, bf16, paged & HBM \\
7p  & Ragged paged attention v2 (mixed step) & Llama-3.1-70B (4096 tok: 48 dec + 8 prefill) & JAX & 1 & TC, bf16, paged & HBM \\
8p  & Dense GEMM & Llama-3.1-70B FFN (8192\x8192\x28672) & JAX & 1 & TC, bf16 & MXU \\
11p & Megablox grouped matmul (MoE) & Qwen3-235B-A22B (32768\x4096\x1536, 128 exp.) & JAX & 1 & TC, bf16$\to$f32 & HBM \\
\midrule
\multicolumn{7}{@{}l}{\textcolor{jbred}{\textbf{B. DeepSeek-V4 long-context inference stack}~\cite{deepseek2026v4}}} \\
51p & Compressed sparse attention: SC gather of top-$k$ FP8 rows + MLA attn + SWA merge & V4-Pro (H128, $k$1024) / V4-Flash (H64, $k$512) & vLLM & 7 & TC+SC, FP8+e8m0, bf16 & SC gather \\
52p & Heavily compressed attention (128\x{} ratio) + SWA merge & V4-Pro / V4-Flash, kv$_c$ 8--72 & vLLM & 6 & TC, byte-packed bf16 & DMA lat. \\
53p & Sliding-window (128) MLA attn, in-kernel cache append, unnormalized $(o,\ell,m)$ & V4-Pro / V4-Flash, up to B256\x kv9216 & vLLM & 7 & TC, byte-packed bf16, in-place & HBM \\
54p & Masked-dense MLA: SC-built top-$k$ mask + dense attn over compressed FP8 KV & V4 (H128, $k$256/1024) & vLLM & 4 & TC+SC, FP8+e8m0 & SC/VPU \\
55p & StreamIndex top-$k$: FP8 lightning-indexer scores + exact SC top-$k$ & V4-Pro ($k$1024) / V4-Flash ($k$512), 64 idx heads & vLLM & 5 & TC+SC, FP8 q, FP8+e8m0 cache & VPU/SC \\
56p & mHC fused post-/pre-residual recombination (4 streams) & V4-Pro (H7168) / V4-Flash (H4096) & vLLM & 5 & TC, bf16 + f32 3-pass GEMM & HBM \\
58p & KV compressor: window softmax-pool $\to$ RMSNorm $\to$ RoPE $\to$ FP8 pack $\to$ paged store & V4 CSA (÷4), HCA (÷128), indexer & vLLM & 8 & TC, f32 state, FP8+e8m0, in-place & DMA lat. \\
\midrule
\multicolumn{7}{@{}l}{\textcolor{jbgreen}{\textbf{C. Serving and mixture-of-experts kernels}}} \\
57p & SparseCore ragged row gather (16-bit row packing) & V4-Pro (8192\x7168) \ldots 16384\x7168 & vLLM & 5 & SC, bf16 & SC DMA \\
59p & Megablox GMM~v2: EP-sharded, FP4 weights $\times$ on-the-fly FP8 activations & V4-Pro (7168$\to$4096, 256/16 exp.), V4-Flash & vLLM & 5 & TC, FP4 e2m1, FP8, bf16 acc & HBM \\
60p & Ragged paged attention v3 (+ hd64 variant), fused KV insert & Llama-3.1-70B mixed, 8B decode, Gemma-2-9B & vLLM & 3 & TC, kv-packed bf16, in-place & HBM \\
61p & Batched RPA: scalar schedule kernel + lane-batched attention & Llama-3.1-8B/70B, Qwen3-32B decode & vLLM & 3 & TC, kv-packed bf16, in-place & HBM \\
\midrule
\multicolumn{7}{@{}l}{\textcolor{jbpurple}{\textbf{D. Linear attention, training loss, and FP8 attention}}} \\
62p & Causal conv1d ($k$=4) + Gated DeltaNet, chunked prefill / batched decode & GDN layer shard (n$_{kq}$2, n$_v$8, d128) & vLLM & 5 & TC, bf16$\to$f32, in-place state & MXU/VPU \\
63p & Gated DeltaNet, recurrent decode + recurrent prefill & GDN layer shard (n$_{kq}$2, n$_v$8, d128) & vLLM & 5 & TC, bf16, f32 state, in-place & VPU \\
64p & Fused linear + softmax cross-entropy (vocab-chunked online LSE) & Llama-3.1-8B, Gemma-2-9B, Qwen2.5-7B, DeepSeek-V3 & TKX & 6 & TC, bf16, megacore & MXU \\
65p & FP8 causal GQA splash attention with per-token scales (\code{jnp} ref.) & Llama-3.1-70B-FP8 / 8B-FP8 & --- & 2 & XLA, FP8 e4m3 + f32 scales & HBM \\
\midrule
\multicolumn{4}{@{}l}{\textbf{Total}} & \textbf{84} & \multicolumn{2}{l}{42,325 lines of baseline code} \\
\bottomrule
\end{tabular}
\end{table}

\paragraph{A. Carried-over expert kernels (8 workloads).}
The eight \lone{} workloads with hand-tuned Pallas references become \ltwo{} tasks whose baseline is that reference. Seven come from the upstream JAX Pallas TPU ops library~\cite{jax_pallas_ops}: flash attention~\cite{dao2022flashattention} (1p), splash attention~\cite{jax_pallas_ops} in a 128/8-head Llama-3.1-405B configuration (2p) and a 64/8-head Llama-3.1-70B configuration (4p), paged attention~\cite{kwon2023efficient} (6p), ragged paged attention~v2~\cite{jiang2026ragged} (7p), the tiled matmul (8p), and the Megablox grouped matmul~\cite{gale2023megablocks} (11p). The eighth, MLA ragged paged decode (3p), is the vLLM TPU backend's multi-head latent attention~\cite{deepseek2024v2} kernel over a paged latent cache of 128 sequences with 9216-token contexts. Six of the eight carry block sizes autotuned by exhaustive grid search in \lone{} (203 configurations evaluated in total), the MLA decode kernel uses hand-set block parameters, and the ragged paged attention kernel carries a comment that its parameters were inherited from a uniform-length workload and never retuned for the ragged trace, which we preserve as part of the task. In \lone{}, these kernels achieved 0.86--6.91\x{} over XLA, with a 2.08\x{} floored geomean~\cite{tschand2026jaxbench}.

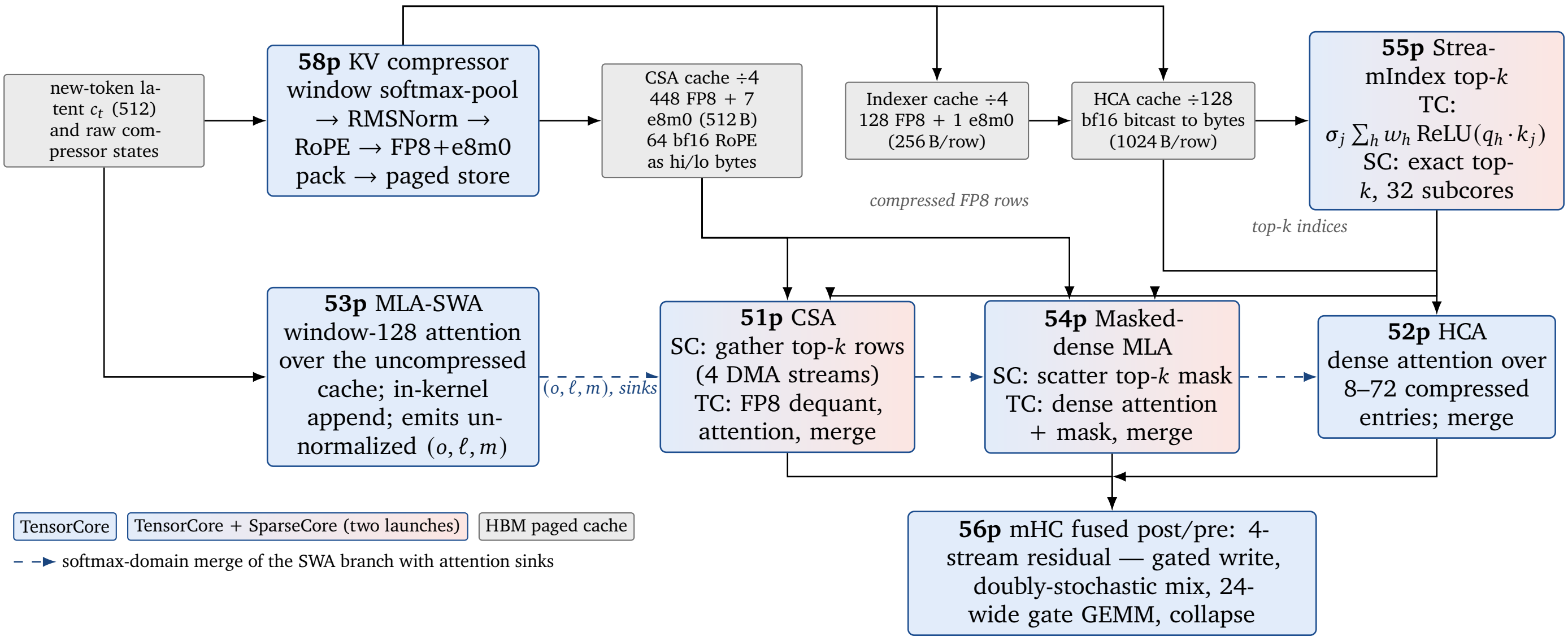
\begin{figure*}[!tp]
    \centering
    \makebox[\linewidth]{
\begin{tikzpicture}[
  font=\scriptsize,
  box/.style={draw, rounded corners=2pt, align=center, inner sep=2.5pt, line width=0.5pt, minimum height=10mm},
  tc/.style={box, fill=tcfill, draw=jbblue!80!black},
  sc/.style={box, fill=scfill, draw=jbred!80!black},
  mixed/.style={box, draw=jbblue!80!black, left color=tcfill, right color=scfill},
  mem/.style={draw, rounded corners=1pt, align=center, inner sep=2pt, line width=0.4pt, fill=hbmfill, draw=black!55, font=\tiny, minimum height=9mm},
  arrow/.style={-{Latex[length=1.6mm]}, line width=0.5pt},
  darrow/.style={-{Latex[length=1.6mm]}, line width=0.5pt, dashed, jbblue!70!black},
  lbl/.style={font=\tiny\itshape, text=black!65, align=center, fill=white, inner sep=0.8pt},
  x=1cm, y=1cm,
]

\node[mem, text width=22mm] (hidden) at (0,0) {new-token latent $c_t$ (512)\\and raw compressor states};
\node[tc, text width=30mm] (comp) at (3.5,0) {\textbf{58p} KV compressor\\window softmax-pool $\to$ RMSNorm $\to$ RoPE $\to$ FP8+e8m0 pack $\to$ paged store};
\node[mem, text width=22mm] (ccsa) at (7.0,0) {CSA cache $\div4$\\448 FP8 + 7 e8m0 (512\,B)\\64 bf16 RoPE as hi/lo bytes};
\node[mem, text width=20mm] (cidx) at (9.75,0) {Indexer cache $\div4$\\128 FP8 + 1 e8m0\\(256\,B/row)};
\node[mem, text width=20mm] (chca) at (12.4,0) {HCA cache $\div128$\\bf16 bitcast to bytes\\(1024\,B/row)};
\node[mixed, text width=28mm] (topk) at (15.6,0) {\textbf{55p} StreamIndex top-$k$\\TC: $\sigma_j\sum_h w_h\,\mathrm{ReLU}(q_h\!\cdot\!k_j)$\\SC: exact top-$k$, 32 subcores};

\node[tc, text width=30mm] (swa) at (3.5,-3.0) {\textbf{53p} MLA-SWA\\window-128 attention over the uncompressed cache; in-kernel append; emits unnormalized $(o,\ell,m)$};
\node[mixed, text width=28mm] (csa) at (8.0,-3.0) {\textbf{51p} CSA\\SC: gather top-$k$ rows (4 DMA streams)\\TC: FP8 dequant, attention, merge};
\node[mixed, text width=28mm] (mdm) at (11.8,-3.0) {\textbf{54p} Masked-dense MLA\\SC: scatter top-$k$ mask\\TC: dense attention + mask, merge};
\node[tc, text width=26mm] (hca) at (15.6,-3.0) {\textbf{52p} HCA\\dense attention over 8--72 compressed entries; merge};

\node[tc, text width=46mm] (mhc) at (11.8,-5.3) {\textbf{56p} mHC fused post/pre: 4-stream residual --- gated write, doubly-stochastic mix, 24-wide gate GEMM, collapse};

\draw[arrow] (hidden) -- (comp);
\draw[arrow] (comp) -- (ccsa);
\draw[arrow] (comp.north) -- ++(0,0.45) -| (cidx.north);
\draw[arrow] (comp.north) -- ++(0,0.45) -| (chca.north);
\draw[arrow] (cidx) -- (chca);   
\draw[arrow] (chca) -- (topk);
\draw[arrow] (hidden.south) |- (swa.west);

\draw[arrow] (ccsa.south) -- ++(0,-0.7) -| (csa.north);
\draw[arrow] (ccsa.south) -- ++(0,-0.7) -| ($(mdm.north)+(-0.5,0)$);
\node[lbl] at (9.9,-0.95) {compressed FP8 rows};
\draw[arrow] (chca.south) -- ++(0,-1.3) -| (hca.north);
\draw[arrow] (topk.south) -- ++(0,-1.0) -| ($(mdm.north)+(0.5,0)$);
\node[lbl] at (14.0,-1.25) {top-$k$ indices};
\draw[arrow] (topk.south) -- ++(0,-1.0) -| ($(csa.north)+(0.5,0)$);

\begin{scope}[on background layer]
\draw[darrow] (swa.east) -- node[below, lbl, text=jbblue!70!black] {$(o,\ell,m)$, sinks} (csa.west);
\draw[darrow] (csa.east) -- (mdm.west);
\draw[darrow] (mdm.east) -- (hca.west);
\end{scope}

\draw[arrow] (csa.south) |- ($(mhc.north)+(0,0.4)$) -- (mhc.north);
\draw[arrow] (mdm.south) -- (mhc.north);
\draw[arrow] (hca.south) |- ($(mhc.north)+(0,0.4)$);

\node[anchor=north west, font=\tiny, align=left] at (-1.2,-4.45) {%
  \tikz{\node[draw, rounded corners=1pt, fill=tcfill, draw=jbblue!80!black, minimum height=3.2mm, inner sep=1.2pt]{\,TensorCore\,};}\hspace{1.2mm}%
  \tikz{\node[draw, rounded corners=1pt, draw=jbblue!80!black, left color=tcfill, right color=scfill, minimum height=3.2mm, inner sep=1.2pt]{\,TensorCore + SparseCore (two launches)\,};}\hspace{1.2mm}%
  \tikz{\node[draw, rounded corners=1pt, fill=hbmfill, draw=black!55, minimum height=3.2mm, inner sep=1.2pt]{\,HBM paged cache\,};}\\[0.6mm]%
  \tikz{\draw[darrow] (0,0) -- (5mm,0);}~softmax-domain merge of the SWA branch with attention sinks%
};

\end{tikzpicture}}
    \caption{\textbf{The DeepSeek-V4 attention stack as seven \ltwo{} workloads.} Arrows show the data flow of one layer at inference time; box colour indicates the compute unit the baseline kernel runs on. The KV compressor (58p) pools raw latent states into 4\x{} (CSA, indexer) and 128\x{} (HCA) compressed paged caches. The StreamIndex kernel (55p) scores compressed entries with FP8 indexer heads on the TensorCore and selects the exact top-$k$ on the SparseCore. Compressed sparse attention is realized either by gathering the selected rows on the SparseCore (51p) or by building a binary mask on the SparseCore and attending densely (54p). Sliding-window MLA (53p) appends the new tokens to the uncompressed cache inside the kernel and emits unnormalized accumulators with running softmax statistics, which 51p/52p/54p merge with their own branch and with attention sinks. mHC (56p) recombines the four residual streams around each sub-layer.}
    \label{fig:dsv4}
\end{figure*}

\paragraph{B. The DeepSeek-V4 long-context inference stack (7 workloads).}
DeepSeek-V4~\cite{deepseek2026v4} makes million-token contexts tractable by compressing the sequence axis of the KV cache and attending sparsely. Its attention layer combines three branches: a 128-token sliding window over the uncompressed latent cache, \emph{compressed sparse attention} (CSA) over a 4\x{} compressed cache in which each query attends to the top-$k$ entries selected by a lightweight indexer~\cite{deepseek2025v32}, and \emph{heavily compressed attention} (HCA) over a 128\x{} compressed cache attended densely. Branch outputs are merged in the online-softmax domain together with per-head attention sinks~\cite{xiao2023streamingllm}. The residual stream itself is widened into four streams by manifold-constrained hyper-connections (mHC)~\cite{xie2025mhc}. \ltwo{} contains the TPU kernels of this stack as integrated in the vLLM TPU backend (Figure~\ref{fig:dsv4}).

\emph{KV compressor (58p).} For each compression-boundary token, the kernel DMAs the pages holding the f32 compressor state of the preceding window ($4\times 2=8$ raw tokens with overlap for CSA and the indexer; 128 for HCA), computes a softmax over the per-token scores within the window, pools the latent vectors, applies RMSNorm and interleaved RoPE on the last 64 dimensions, quantizes to FP8 e4m3 with power-of-two e8m0 scales per 64-element block, and scatters the packed record into the paged cache at the slot given by \code{kv\_slot\_mapping}. Eight configurations cover prefill and decode for all three cache types at batch 16 and 512; the decode caches reach 5.4\,GB.

\emph{StreamIndex top-$k$ (55p).} The lightning indexer~\cite{deepseek2025v32} scores each compressed entry $j$ for query $t$ as $s_{tj}=\sigma_j\sum_{h}w_{th}\,\mathrm{ReLU}(q_{th}\cdot k_j)$ over 64 FP8 indexer heads of dimension 128, where $\sigma_j$ is the key's e8m0 scale and $w_t$ are per-token head weights, with validity and causal masks applied at compressed granularity. Scores are written to HBM as f32 rows and an exact, hierarchical two-stage top-$k$ runs on all 32 SparseCore subcores. The output is a set of $k\in\{256,512,1024\}$ compressed indices per token in unspecified order, $-1$ padded; the baseline declares \code{\_sort\_before\_compare} so that the harness compares rows as sets.

\emph{Compressed sparse attention (51p).} Given the top-$k$ indices, a SparseCore kernel gathers the selected 512-byte nope records and 128-byte RoPE records into contiguous HBM buffers using four concurrent indirect-DMA streams; padding indices are redirected to pseudo-random pages to avoid hot-spotting. A TensorCore kernel then dequantizes FP8 to bf16 (the e8m0 scales are decoded with 32-bit shifts and broadcast through a one-hot matmul on the MXU, because 16-bit vector shifts do not legalize on v6e), computes $128\times 512$ by $k\times 512$ attention per token, and merges the result with the sliding-window branch's $(o,\ell,m)$ and the attention sinks. Seven configurations span batch-256 decode at 9216-token context and the first and last 1024-token chunks of a prefill for both V4-Pro and V4-Flash.

\emph{Masked-dense MLA (54p).} The same operator realized without a gather: a SparseCore kernel scatters ones into an \code{int32} row per token at the top-$k$ positions, and a dense ragged paged attention kernel over the full compressed cache applies the mask additively. This is the implementation the vLLM backend selects for short prefills, where overlapping top-$k$ sets make the gather hot-spot. Its FLOP count reflects the dense work actually performed.

\emph{Heavily compressed attention (52p).} Dense ragged paged MLA attention over the 128\x{} compressed cache, stored as bf16 bitcast into bytes because, at this ratio, the FP8 path costs more than it saves. Compressed contexts are only 8--72 entries long, so the kernel is latency-bound: each decode sequence is a grid step whose matmul has at most 128 columns, and the baseline carries a \code{TODO} to batch decode queries.

\emph{Sliding-window MLA (53p).} Attention over the uncompressed latent cache with a 128-token window, implemented with an unsigned-comparison window test, in-kernel page-granular write-back of the new tokens' KV into the cache, a batched decode kernel that processes 32 sequences per step, and a per-sequence kernel for prefill. It returns the unnormalized output and the $(\ell,m)$ statistics consumed by 51p, 52p, and 54p. The batch-256 decode caches are 2.5\,GB.

\emph{mHC (56p).} The fused seam between two sub-layers of a four-stream residual stack: the sub-layer output is written into the streams with learned gates, the streams are mixed by a $4\times4$ doubly-stochastic matrix, a gate projection of width 24 is computed with an exact three-pass bf16 split GEMM, and the next sub-layer's input is collapsed from the streams. The kernel is the only \ltwo{} baseline whose grid is megacore-parallel.\footnote{The file's docstring calls this operator ``multi-head concatenation''; the code implements the fused post/pre operator of manifold-constrained hyper-connections~\cite{xie2025mhc}, and we name it accordingly.}

\paragraph{C. Serving and mixture-of-experts kernels (4 workloads).}
\emph{Ragged paged attention v3 (60p)} is the current vLLM TPU attention kernel~\cite{jiang2026ragged}. Relative to v2 (7p) it fuses insertion of the new tokens' K/V into the paged cache (the 1\,GiB cache is an aliased output), packs pairs of bf16 heads into 32-bit words in a five-dimensional cache layout and unpacks them with strided loads, dispatches up to three case-specialized kernels (decode, chunked prefill, mixed) with separate fetch and compute block sizes, pads the head stride to avoid bank conflicts, and software-pipelines the softmax of one KV head against the PV matmul of the previous one. The file includes a 4{,}300-line table of tuned block sizes, of which only the hd64 variant's table is consulted. Three configurations cover the Llama-3.1-70B mixed step, Llama-3.1-8B pure decode, and Gemma-2-9B~\cite{gemma2024gemma2} with head dimension 64. \emph{Batched RPA (61p)} is the experimental successor: a scalar-only Pallas kernel precomputes a load-balanced schedule of (sequence, query block, KV block) work units and their DMA descriptors into SMEM-resident tables, and the attention kernel executes the schedule eight sequences at a time with batched \code{dot\_general} and triple-buffered custom \code{BufferedRef}s. Its three configurations are pure-decode batches of 64 sequences at Llama-3.1-8B, Llama-3.1-70B, and Qwen3-32B~\cite{qwen2025qwen3} dimensions. \emph{Megablox GMM v2 (59p)} is an expert-parallel grouped matmul with FP4 e2m1 weights~\cite{rouhani2023microscaling}, per-expert sub-channel f32 scales, on-the-fly per-row FP8 e4m3 quantization of the bf16 activations inside the kernel~\cite{micikevicius2022fp8}, bf16 accumulation, in-kernel metadata construction, M-bucketing by \code{lax.switch} so that partially filled tiles run smaller matmuls, and DMA zero-fill of the output rows belonging to non-local experts. Configurations use DeepSeek-V4-Pro (7168$\to$4096, 256 experts, 16 local) and V4-Flash dimensions at 8K and 16K tokens; with 32--64 tokens per local expert the kernel is weight-streaming bound. \emph{SparseCore ragged gather (57p)} gathers rows \code{x[indices[i]]} for a dynamic range $[\text{start},\text{end})$ on the SparseCore, using indirect \code{BlockSpec}s over 32-bit words that each hold two packed bf16 rows and unpacking them on the SparseCore vector unit. It has zero FLOPs by construction and is reported in GB/s.

\paragraph{D. Linear attention, training loss, and FP8 attention (4 workloads).}
\emph{Gated DeltaNet (63p)} and \emph{causal conv1d + Gated DeltaNet (62p)} are the token-mixing kernels of hybrid linear-attention models such as Qwen3-Next~\cite{qwen2025qwen3next} and Kimi Linear~\cite{moonshot2025kimilinear}. Both implement the gated delta rule~\cite{yang2025gated, yang2024deltanet} $S_t=\alpha_t S_{t-1}+\beta_t k_t^{\top}(v_t-\alpha_t k_t S_{t-1})$, $o_t=q_tS_t$ with L2-normalized $q,k$, a $4{:}1$ value-to-key head ratio, and per-request f32 recurrent states selected by \code{state\_indices} with vLLM's null-block convention. 63p is purely recurrent: a decode kernel that batches single-token requests and a per-sequence kernel that steps token by token, both with manual double-buffered state DMA across sequence boundaries. 62p prepends a depthwise causal convolution of width 4 with a carried \code{conv\_state} and implements the prefill path with the chunked WY-form algorithm (cumulative gating, a blockwise triangular solve, and MXU-filling concatenations) using custom \code{BufferedRef} subclasses inside \code{emit\_pipeline}. Five configurations each cover prefill at 256--8192 tokens, 64-request decode, and a mixed batch. \emph{Linear + softmax cross-entropy (64p)} is Tokamax's fused LM-head loss~\cite{hsu2024liger}: a $(B,V,H)$ grid accumulates \code{x@w} tiles in VMEM, subtracts the one-hot target logit, and folds the block log-sum-exp into a running \code{logaddexp} so that the $B\times V$ logits never reach HBM; a heuristic picks block sizes from a VMEM model and the kernel splits the batch axis across the two TensorCores. Six configurations span Llama-3.1-8B, Gemma-2-9B ($V=256{,}000$), Qwen2.5-7B~\cite{qwen2024qwen25}, and DeepSeek-V3~\cite{liu2024deepseek} vocabularies, with up to 1.9\,GB of weights and 8.6\,TFLOP per call. \emph{FP8 splash attention (65p)} is causal GQA attention with FP8 e4m3 $q,k,v$ and per-token f32 scales derived from the e4m3 maximum of 448. Its reference is a block-tiled online-softmax implementation in plain \code{jnp} that dequantizes to f32 before the loop; no production Pallas kernel existed for this operator, and the task is effectively to write one, with the bf16 splash kernel of 4p available as a template.

\FloatBarrier
\subsection{Interface and Multi-Configuration Protocol}
\label{sec:interface}

\ltwo{} retains the \lone{} module interface and extends it in three places. Each \code{baseline.py} exposes \code{CONFIG} (the default configuration), optionally \code{CONFIGS} (all named configurations), \code{create\_inputs} taking a \code{dtype} and an optional \code{config}, \code{workload(*inputs)}, and optionally \code{get\_flops}. A candidate kernel is a Python file that exports \code{workload(*inputs)} with the same positional signature and returns the same pytree of outputs, including any aliased caches or states. Two module-level flags communicate contract details to the harness: \code{\_sort\_\allowbreak before\_\allowbreak compare = True} declares that the order of elements along the last axis of every output leaf is not part of the contract (used by 55p, whose top-$k$ indices are an unordered set), and \code{\_skip\_jit} exempts a workload from outer \code{jax.jit} (unused in \ltwo{}).

Alongside each baseline, a task manifest (\code{kernel\_task.yaml}) carries the \code{get\_inputs()} generator for every configuration, any static arguments, and the numerical tolerance. The default tolerance is $\mathrm{atol}=\mathrm{rtol}=10^{-2}$, as in \lone{}. Three operators declare looser tolerances because their baselines accumulate or store in reduced precision: Megablox GMM~v2 (FP8\x FP4 inputs with bf16 accumulation) declares $0.1$, and ragged paged attention v2 and v3 (bf16 running softmax state) declare $0.2$. Tighter tolerances than the default are declared for several carried-over kernels in their \code{CONFIG} dictionaries ($2\times10^{-3}$ for flash attention, $3\times10^{-3}$ for splash attention) and are retained as metadata.

The multi-configuration gate works as follows. For each workload the harness instantiates every configuration in \code{CONFIGS}, runs the baseline to obtain the reference output, runs the candidate on the same inputs, and compares every output leaf after conversion to f32 with \code{np.allclose} (after sorting along the last axis if \code{\_sort\_before\_compare} is set). Shape or leaf-count mismatches fail immediately. A candidate is \emph{correct} only if all configurations pass. Timing is then performed per configuration with the device-side profiler methodology of \lone{} (5 warm-up and 50 timed iterations, median of the \code{jit\_*} device events), and the workload's speedup is the geometric mean over its configurations of $t_{\text{expert}}/t_{\text{candidate}}$. Pinning the input generator to the manifest, rather than letting the agent author it, is what prevents a kernel from being specialized to one shape.

\subsection{Characterization}
\label{sec:characterization}

\begin{figure}[!tbp]
\centering
\includegraphics[width=\linewidth]{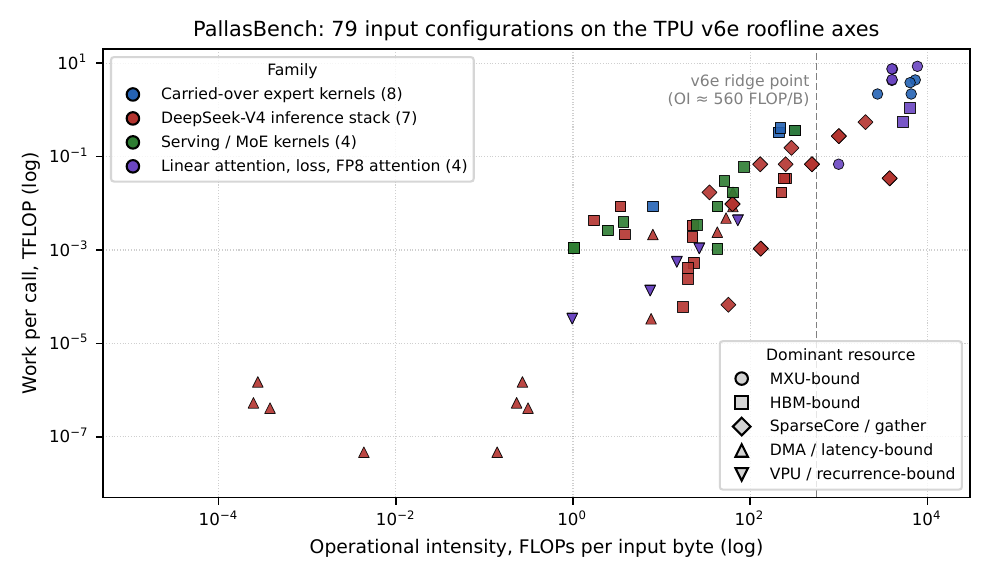}
\caption{\textbf{Where the \ltwo{} configurations sit on the TPU v6e roofline axes.} Each marker is one of the 79 configurations with a nonzero FLOP count (the five SparseCore gather configurations are pure data movement). The $x$-axis is \code{get\_flops()} divided by the total byte footprint of \code{create\_inputs()}; because serving kernels read only the live fraction of their paged caches, this is a lower bound on true operational intensity. Colour encodes the workload family and marker shape the dominant resource of the baseline. The MLA decode kernel (3p) has no \code{get\_flops()} and uses the analytic count $128\cdot128\cdot2\cdot9216\cdot(576+512)$. Unlike \lone{}, where problem sizes were tuned toward the MXU-bound regime, \ltwo{} inherits production shapes: only the dense GEMM, the attention prefills, and the fused linear--cross-entropy are compute-bound, while decode-time serving kernels sit two to five orders of magnitude below the ridge point.}
\label{fig:roofline}
\end{figure}

Figure~\ref{fig:roofline} places all configurations with a nonzero FLOP count on the v6e roofline axes (918\,TFLOPS bf16, 1640\,GB/s HBM, ridge point $\approx$560\,FLOP/byte~\cite{williams2009roofline, google2024trillium}). The suite spans eight orders of magnitude in work per call, from 47\,KFLOP for the small CSA compressor configuration to 8.6\,TFLOP for the Llama-3.1-8B cross-entropy at 8192 tokens, and seven orders of magnitude in operational intensity. The compute-bound cluster above the ridge point consists of the dense GEMM, the three bf16 attention kernels at 4096-token sequence length, the FP8 splash reference, the fused cross-entropy, and the DeepSeek-V4 prefill configurations of CSA and masked-dense attention. Everything else is bound by HBM bandwidth, DMA issue rate, SparseCore gather throughput, or a serial recurrence. This distribution is deliberate. Production serving is dominated by decode, and decode kernels are exercises in data movement: a 64-sequence Llama-3.1-8B decode step in batched RPA performs 1.1\,GFLOP while streaming roughly 274\,MB of KV cache, about 4\,FLOP per byte.

\begin{figure}[!tbp]
\centering
\includegraphics[width=0.92\linewidth]{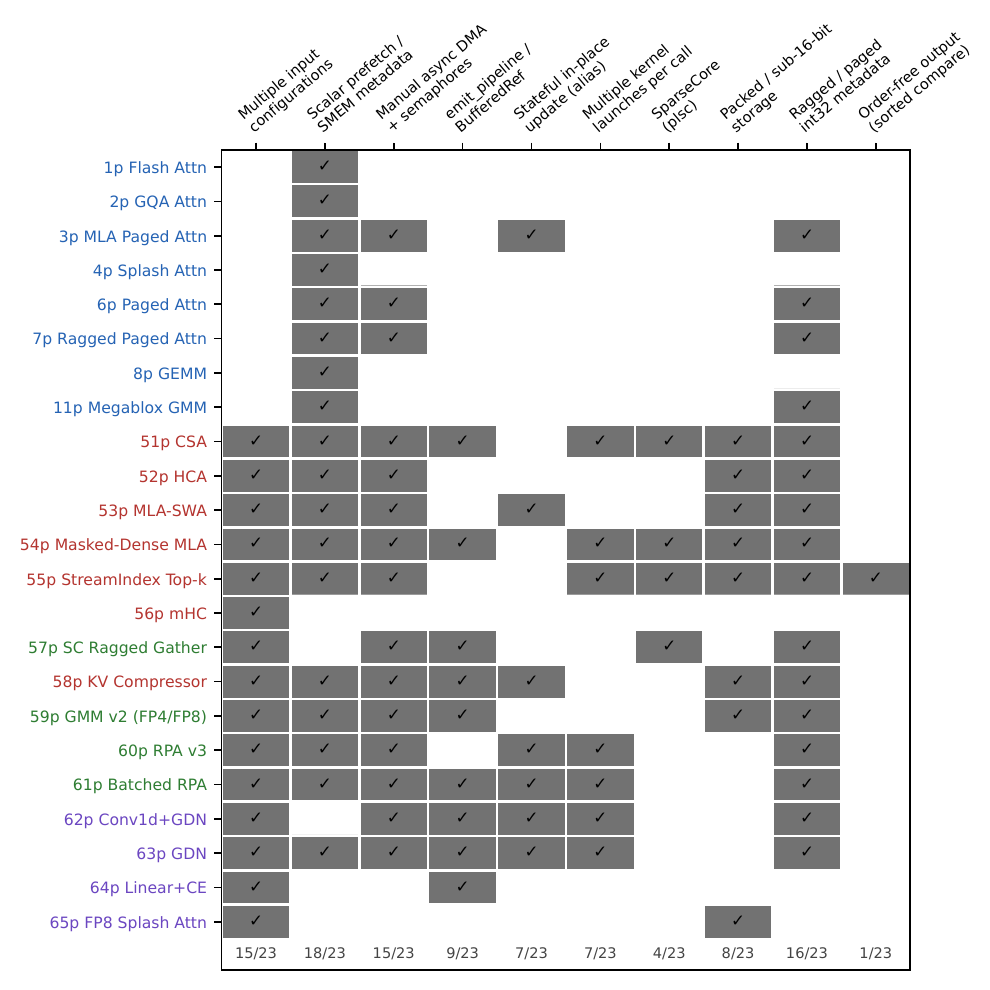}
\caption{\textbf{Programming-model and hardware features exercised by each \ltwo{} baseline.} Columns are determined from the kernel source and task manifests; row colour follows the family colouring of Table~\ref{tab:catalogue}. Eighteen baselines pass metadata through scalar prefetch into SMEM, fifteen issue their own asynchronous DMAs with semaphore bookkeeping, nine build on \code{emit\_pipeline} (three of them with custom \code{BufferedRef} subclasses), seven update caller-owned state in place, seven launch more than one kernel per call, four run on the SparseCore, and eight operate on packed or sub-16-bit storage. None of the \lone{} baselines, which were idiomatic XLA, had any of these properties.}
\label{fig:features}
\end{figure}

Figure~\ref{fig:features} tabulates the programming-model features each baseline uses. These are the mechanisms an agent must master to modify, let alone improve, the kernel it is given. Scalar prefetch (18 of 23) places page tables, cumulative query lengths, sequence distributions, and in several kernels \emph{mutable} semaphore-slot and buffer-index state in SMEM so that a grid step can know what its predecessor left in flight. Manual DMA (15 of 23) ranges from the per-page \code{make\_async\_copy} loops of paged attention, which issue 256 four-kilobyte copies per block (128 each for K and V), to the conditional ragged state transfers of the Gated DeltaNet kernels, whose DMA sizes are zero or one depending on whether a sequence has an initial state. In-place semantics (7 of 23) bring vLLM's conventions into the benchmark: slot zero of a recurrent-state buffer is a null block that must remain well defined, and a brand-new prefill landing on a freshly allocated slot must overwrite, not accumulate into, whatever a previous tenant left behind. SparseCore kernels (4 of 23) are written against a different mesh (\code{VectorSubcoreMesh}), a different memory model, and a different set of primitives (\code{pl.Indirect}, \code{store\_scatter}, \code{parallel\_loop}) than TensorCore kernels, and three of the four combine SparseCore and TensorCore stages in one workload. Sub-16-bit storage (8 of 23) requires bit-level manipulation that Mosaic does not always legalize directly, as the 32-bit widening of e8m0 scale decoding in 51p illustrates.

\FloatBarrier
\section{MaxKernel: The Agentic Optimization Loop}
\label{sec:maxkernel}

\begin{figure}[!tbp]
    \centering
    \resizebox{\linewidth}{!}{
\begin{tikzpicture}[
  font=\footnotesize,
  box/.style={draw, rounded corners=2pt, align=center, minimum height=9.5mm, inner sep=3pt, line width=0.5pt},
  orch/.style={box, fill=jbpurple!12, draw=jbpurple!80!black},
  phase/.style={box, fill=tcfill, draw=jbblue!80!black, text width=22mm, minimum height=12.5mm},
  state/.style={box, fill=hbmfill, draw=black!60},
  tpu/.style={box, fill=scfill, draw=jbred!80!black},
  kb/.style={box, fill=xlafill, draw=jbgreen!70!black},
  arrow/.style={-{Latex[length=2mm]}, line width=0.6pt},
  darrow/.style={-{Latex[length=2mm]}, line width=0.6pt, dashed},
  dbl/.style={{Latex[length=2mm]}-{Latex[length=2mm]}, line width=0.6pt},
  lbl/.style={font=\scriptsize\itshape, text=black!65, align=center, fill=white, inner sep=1pt},
  panel/.style={draw, rounded corners=4pt, dashed, line width=0.4pt, inner xsep=6pt, inner ysep=7pt},
  ptitle/.style={anchor=south west, font=\small\bfseries, inner sep=1pt},
]

\node[orch, text width=30mm] (orch) at (0,1.35) {Orchestrator (skill)\\\scriptsize re-reads \code{state.json} at every decision; dispatches one worker per iteration; never writes code};
\node[state, text width=30mm] (state) at (0,-1.35) {\code{state.json}\\\scriptsize iteration counter, per-iteration history, best kernel so far};
\draw[dbl] (orch) -- node[right, lbl] {read / write} (state);

\node[phase] (plan) at (5.6,1.35) {1.\ Plan\\\scriptsize roofline, profile diagnosis, falsifiable hypotheses};
\node[phase] (impl) at (8.6,1.35) {2.\ Implement\\\scriptsize Pallas kernel written to the plan};
\node[phase] (comp) at (11.6,1.35) {3.\ Compile\\\scriptsize on the TPU; $\le 6$ repair attempts};
\node[phase] (test) at (11.6,-1.35) {4.\ Test\\\scriptsize correct on every cfg; paired timing};
\node[phase] (auto) at (8.6,-1.35) {5.\ Autotune\\\scriptsize bounded sweep; fastest correct trial};
\node[phase] (prof) at (5.6,-1.35) {6.\ Profile\\\scriptsize XProf trace $\to$ profile summary};

\draw[arrow] (plan) -- (impl);
\draw[arrow] (impl) -- (comp);
\draw[arrow] (comp) -- (test);
\draw[arrow] (test) -- (auto);
\draw[arrow] (auto) -- (prof);
\draw[darrow] (prof.north) -- node[right, lbl] {next iteration} (plan.south);

\begin{scope}[on background layer]
  \node[panel, fit=(plan) (impl) (comp) (test) (auto) (prof)] (wp) {};
\end{scope}
\node[ptitle] at ($(wp.north west)+(0,0.04)$) {Worker: one iteration, fresh context, every artifact verified on disk};

\draw[arrow] (orch.east) -- node[above, lbl] {dispatch iter.\ $n$} (orch.east -| wp.west);
\draw[arrow] (wp.west |- state.east) -- node[above, lbl] {commit iter.\ $n$} (state.east);

\node[tpu, text width=42mm] (tpu) at (6.0,-4.25) {TPU job queue\\\scriptsize \code{tpu\_client.py} (host) $\to$ \code{tpu\_server.py} (TPU VM): compile, correctness + timing, autotune sweep, profile};
\node[kb, text width=42mm] (kb) at (11.2,-4.25) {Knowledge base\\\scriptsize four curated TPU guides; local wiki of TPU architecture notes and Pallas patterns; API lookup};

\draw[dbl] (tpu.north) -- node[right, lbl] {jobs / results} (tpu.north |- wp.south);
\draw[darrow] (kb.north) -- node[right, lbl] {retrieval} (kb.north |- wp.south);

\end{tikzpicture}}
    \caption{\textbf{The MaxKernel loop.} An orchestrator skill re-reads \code{state.json} and dispatches a worker subagent once per iteration; the worker runs the six phases in a fresh context by dispatching single-phase specialists and verifying each artifact on disk. Compilation, correctness and timing, autotuning sweeps, and profiling are jobs submitted to a queue on the TPU VM. Planning and implementation draw on curated TPU guides, a local wiki of TPU architecture notes and Pallas patterns, and an API lookup tool.}
    \label{fig:maxkernel}
\end{figure}
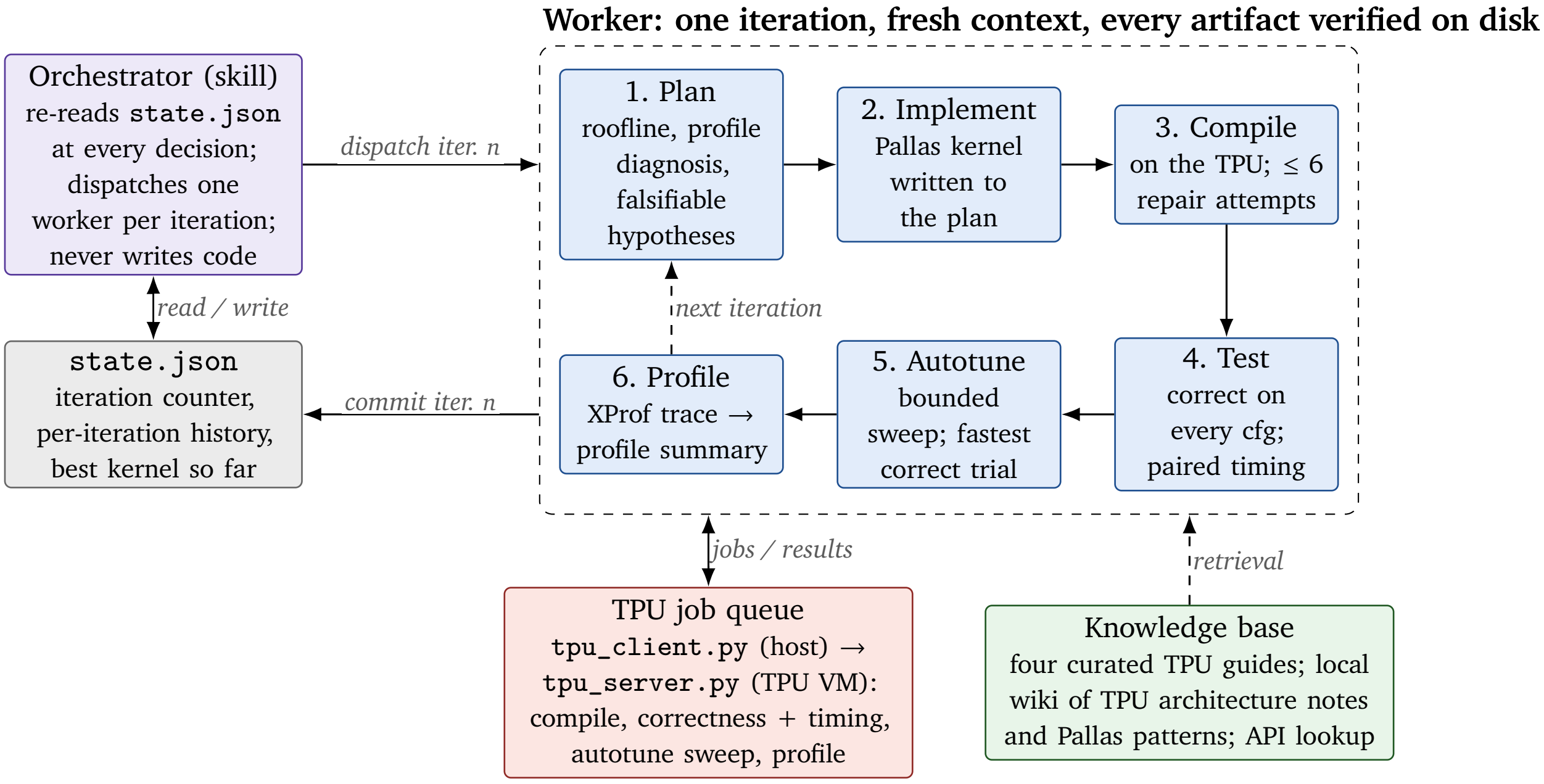

The optimization loop we evaluate alongside the plain coding agent in Section~\ref{sec:results} is MaxKernel, an open-source agent for writing and optimizing Pallas TPU kernels, released alongside \jb{}.\footnote{\url{https://github.com/AI-Hypercomputer/accelerator-agents/tree/main/maxkernel}} MaxKernel is a harness rather than a model: a skill, a set of subagent prompts, and a collection of small deterministic programs that install into a general-purpose coding agent (Claude Code or Google Antigravity) and turn it into a closed self-refinement loop---\emph{plan $\to$ implement $\to$ compile $\to$ test $\to$ autotune $\to$ profile}---that runs for a fixed budget of iterations (five by default) and keeps the fastest kernel that passed correctness (Figure~\ref{fig:maxkernel}, Table~\ref{tab:maxkernel-phases}). Every phase is grounded in hardware: candidates are compiled on a TPU, correctness and latency are measured there, and each plan after the first is written from an XProf trace of the previous kernel rather than from the model's expectation of it. We describe the loop as it runs on a \ltwo{} task, where the input is the expert \code{baseline.py}; the same system accepts PyTorch and CUDA inputs through a conversion front end (golden-value capture, a mechanical \code{torchax} oracle, and a port-verification gate) that \ltwo{} does not exercise.

\paragraph{Three tiers and one file of state.} The loop is organized so that no context window ever holds more than one iteration. An \emph{orchestrator} (the skill) owns the run: it classifies the input, initializes a run directory, and then executes a mechanical control loop that re-reads \code{state.json} from disk at every decision and dispatches a \emph{worker} subagent for iteration $n{+}1$ while \code{state.iteration} is below the budget. The orchestrator never reads or writes kernel code. The worker runs exactly one iteration in a fresh context with no memory of the conversation and in turn dispatches nineteen single-phase \emph{specialists}, twelve of which are exercised on a JAX input; each reads its inputs from the run directory, writes one artifact, and returns a short report. The worker trusts the artifact, not the report: after every dispatch it checks that the expected file exists and is non-empty, retries the dispatch if not, and after three attempts logs the failure and stops. The orchestrator applies the same rule one level up, checking that \code{state.iteration} advanced on disk and allowing three attempts per iteration before an emergency stop that publishes the best kernel found so far. Because all state is external, a run survives a subagent dying mid-iteration and resumes from \code{state.json}.

\paragraph{Run setup.} Before the first iteration the worker prepares the baseline and the harness once. The input is classified by deterministic marker matching as JAX, PyTorch, or CUDA; a \ltwo{} baseline is JAX, so it becomes \code{base.py} unchanged. The test harness is assembled rather than written: a specialist authors only \code{get\_inputs()}, which returns one \code{(dynamic\_args, static\_args)} tuple per declared configuration, and a program concatenates it with a fixed template and with \code{base.py} bound as \code{base\_computation} in an isolated namespace, so that two kernels defining the same helper names cannot collide. The assembled harness is validated on the TPU with the baseline on both sides, which proves that it runs and records the baseline's latency in isolation as a drift reference; that number is never used to compute a speedup.

\begin{table}[!tbp]
\centering
\footnotesize
\setlength{\tabcolsep}{4pt}
\caption{One MaxKernel iteration. Each phase is executed by a single-purpose subagent in its own context; the mechanical steps are plain programs that the agent invokes but cannot alter. ``Budget'' is the retry allowance inside the phase; a phase that exhausts it fails the iteration, and the orchestrator allows three attempts per iteration before an emergency stop.}
\label{tab:maxkernel-phases}
\begin{tabular}{@{}L{1.6cm} L{4.3cm} L{4.9cm} L{2.9cm} L{1.5cm}@{}}
\toprule
\textbf{Phase} & \textbf{The subagent reads} & \textbf{Deterministic tooling} & \textbf{Artifact} & \textbf{Budget} \\
\midrule
Plan & \code{base.py}, harness inputs, previous plan, kernel, profile and autotune summaries, TPU guides, wiki & per-generation roofline and VMEM envelope; numerical rule for the starting kernel & \code{kernel\_plan.md} & 3 dispatches \\
Implement & plan, chosen starting kernel, harness, wiki & wiki retrieval and API lookup tools & \code{optimized.py} & 3 dispatches \\
Compile & compiler error, history of attempts & \code{compilation\_test} job on the TPU & compiling \code{optimized.py} & 6 attempts \\
Test & --- & harness assembly; \code{correctness\_test} job; paired baseline/candidate timing & \code{CORRECTNESS}, \code{BASE\_TIME}, \code{RESULT\_TIME}, \code{SPEEDUP} & --- \\
Autotune & kernel, plan, hardware envelope, previous measurements & Cartesian sweep on the TPU; fastest correct trial selected and substituted by \code{apply\_best\_config.py} & tuned \code{optimized.py}, \code{autotune\_\allowbreak summary.md} & 10--100 trials \\
Profile & XProf trace & \code{jax.profiler} trace; DMA/compute ratio, SQL over trace events, overview metrics, HLO dump & \code{profile\_\allowbreak summary.md} & --- \\
Update & --- & strict-latency best-so-far rule; \code{state.json} rewritten & history entry & --- \\
\bottomrule
\end{tabular}
\end{table}

\paragraph{Plan.} The planner is where the loop reasons about performance, and its prompt fixes the order in which it may do so. It first writes a first-principles analysis: arithmetic intensity against the target generation's roofline (for v6e, 918\,TFLOP/s, 1638\,GB/s, two 256$\times$256 MXUs per TensorCore, 128\,MiB of physical VMEM with a 32\,MiB default scoped limit), the bytes a kernel touches versus the bytes it needs under tiled layouts, and a VMEM budget in which every pipelined block counts twice for double buffering; the task is classified as memory-, compute-, or dispatch-bound before any transformation is proposed. From the second iteration on, the planner compares the previous plan's predicted speedup with the measured one and classifies the previous profile into one of four bottleneck signatures---DMA and sync-wait dominance, idle MXUs or ALU-bound compute, register spills and relayouts (\code{vst}/\code{vld} inside compute blocks, \code{vxpose}), or unfused XLA boundaries around the custom call---each routed to the relevant parts of four curated TPU guides (memory overlap and pipelining, MXU and register optimization, profile diagnostics, Pallas--XLA interaction) and to a local wiki of TPU architecture notes and Pallas patterns queried through a three-tier retrieval tool. Its starting point is decided by a numerical rule rather than by judgement: it builds on iteration $n{-}1$'s kernel only if that kernel compiled, passed correctness, and measured a speedup strictly above $1.0$; otherwise it restarts from \code{base.py} with a different strategy. The resulting plan fixes block sizes, grid, memory placement, and an expected speedup, and every hypothesis carries a provenance tag (\code{ROOFLINE}, \code{PROFILE-iter}$k$, \code{WIKI-}$\langle$page$\rangle$) together with a falsifiable statement of the mechanism it predicts, such as a drop in HBM bytes per call, that the next iteration checks against the profile.

\paragraph{Implement.} The implementer writes \code{iter$n$/optimized.py} to the plan and nothing else. It must use the plan's block sizes and grid, carry forward the measured refinements of the chosen starting kernel (autotuned blocks, \code{pl.when} guards, layout workarounds), expose the baseline's \code{computation} signature, accumulate matmuls in 32 bits, keep Python control flow and dynamically sized scratch out of kernel bodies, and add no exception handling, since a \code{try}/\code{except} would mask the compiler errors the next phase depends on. For syntax, lowering constraints, and code patterns it queries the same local wiki as the planner, together with an API lookup tool for Pallas and Mosaic signatures.

\paragraph{Compile and repair.} The kernel is compiled on the TPU through a job queue (\code{tpu\_client.py} on the host, \code{tpu\_server.py} on the TPU VM) that serializes jobs, enforces timeouts, and returns stdout, exit code, and any trace artifacts. On failure a repair specialist receives the error together with the history of all previous attempts and is instructed to change only what prevents compilation, not the strategy; six attempts are allowed before the iteration is recorded as a compilation failure.

\paragraph{Test.} The validated harness is concatenated with the candidate bound as \code{opt\_computation} and run as a single TPU job. For each configuration it runs baseline and candidate on the same inputs, checks shapes, and compares every output leaf with \code{allclose} at the task tolerance; only if every configuration passes does it time the two kernels back to back in the same process---five warm-up and twenty timed launches each, with input layouts aligned to the compiled executable's preferred formats---and print the geometric mean over configurations of baseline latency, candidate latency, and speedup. The worker parses these lines verbatim; it never derives a latency from job wall-clock, which includes queueing and compilation, and never computes a speedup itself.

\paragraph{Autotune.} A tuning specialist rewrites the kernel as a template whose tunable constants are upper-case placeholders and proposes a Cartesian search space that is kept small (10--100 trials), aligned to the hardware (multiples of the MXU and vector-lane widths, and where possible divisors of the problem dimensions), and informed by the previous iteration's measurements. Each trial is the full test harness with one substitution, executed on the TPU under per-trial and total timeouts. A deterministic tool selects the fastest trial among those that exited cleanly \emph{and} passed correctness and substitutes it into \code{optimized.py}; a summary of the sweep is written for the next plan, and the agent never nominates the winner.

\paragraph{Profile.} A specialist wraps the tuned kernel in a \code{jax.profiler} trace with compute-and-sync TPU tracing and runs it three times on the TPU; the queue returns the XProf trace. A summarizer then reads the trace with offline tools rather than by hand: the ratio of DMA and synchronization-wait time to compute time in the last step, SQL queries over trace events for the longest-running ops and the gaps between \code{vmatmul} issue and \code{vpop}, XProf's overview metrics (MXU utilization, HBM bandwidth utilization relative to the hardware limit, step time), and the compiled HLO around the custom call. It writes \code{profile\_summary.md} with the utilization figures, the dominant ops, concrete recommendations, and a verdict on whether significant headroom remains. This file is the primary input to the next plan, whose first step is to set the previous plan's predicted mechanism and speedup against what the trace and the paired measurement actually show.

\paragraph{State update and termination.} The worker appends the iteration to \code{state.history} and updates the best-so-far by an explicit rule: a kernel that failed to compile or failed correctness can never become the best, however fast it timed; otherwise it displaces the incumbent only if its paired latency is strictly lower. Ranking uses absolute latency rather than speedup, because the baseline is re-measured every iteration and a ratio moves when its denominator does. When \code{state.iteration} reaches the budget, the orchestrator copies the best kernel to the top of the run directory, or reports that no iteration produced a correct kernel, and prints one row per iteration with compile and correctness outcomes, latencies, speedup, and the starting point each plan chose. A five-iteration run therefore spends at most five planned candidates, each with up to six compilation attempts, and five bounded autotuning sweeps; it is the unit we report in Section~\ref{sec:results}. MaxKernel's internal harness exists to steer the search, and the numbers in Section~\ref{sec:results} follow the protocol of Section~\ref{sec:eval}.

\FloatBarrier
\section{Evaluation Protocol}
\label{sec:eval}

\paragraph{Gates.} As in \lone{}, two gates precede any performance measurement. \emph{Compilability}: the candidate must lower to a valid JAX/Pallas program on TPU v6e. \emph{Correctness}: the candidate must match the baseline on every declared configuration under the manifest tolerance (Section~\ref{sec:interface}). \ltwo{} adds a third requirement implicit in the output contract: candidates for stateful workloads must return the updated cache or state with the same aliasing behaviour, and the harness compares those leaves too.

\paragraph{Speedup over the expert.} The primary metric is the per-workload speedup over the workload's configurations, measured with device-side profiler timing, and its two cross-workload aggregates:
\begin{equation}
s_w=\Bigl(\prod_{c\in\mathcal{C}_w}\frac{t^{\text{expert}}_{w,c}}{t^{\text{cand}}_{w,c}}\Bigr)^{1/|\mathcal{C}_w|},
\qquad
\mathrm{GM}^{\geq1}=\Bigl(\prod_{w}\max(s_w,1)\Bigr)^{1/W},
\qquad
\mathrm{GM}=\Bigl(\prod_{w\,\text{correct}} s_w\Bigr)^{1/W_{\text{correct}}}.
\end{equation}
$\mathrm{GM}^{\geq1}$ floors each workload at $1\times$ and counts incorrect candidates as $1\times$, for comparability with \lone{}; $\mathrm{GM}$ is unfloored over correct candidates and exposes regressions that the floor hides. Against an expert baseline a correct-but-slower kernel is informative, and we report it.

\paragraph{Parity and win rates.} Because the expected speedup on many \ltwo{} tasks is close to one, we report two coverage metrics alongside the geomean: \emph{parity}, the fraction of workloads whose returned kernel is correct and within 5\% of the expert ($s_w\geq0.95$), and \emph{win}, the fraction that beats the expert by at least 5\% ($s_w\geq1.05$). Win is the \ltwo{} analogue of \lone{}'s fast$_1$@$N$, evaluated on the one kernel each configuration returns; parity separates ``reproduced the expert'' from ``could not.''

\paragraph{Per-family and per-feature breakdowns.} Every result is additionally reported per family (Table~\ref{tab:catalogue}) and per feature (Figure~\ref{fig:features}), so that, for example, correctness on SparseCore workloads or on stateful workloads can be read off directly.

\paragraph{Evaluated configurations.} We evaluate one general-purpose coding agent, Antigravity running Gemini Argon, in two configurations. (1)~\textbf{Antigravity baseline}: the agent is pointed at the workload's \code{baseline.py} with the \ltwo{} task statement (Appendix~\ref{app:prompts}) and edits the kernel file directly, with no kernel-specific skill installed. (2)~\textbf{Antigravity + MaxKernel}: the same agent and model with the MaxKernel skill and subagents of Section~\ref{sec:maxkernel} installed, which runs its fixed budget of five plan--implement--compile--test--autotune--profile iterations and returns the fastest kernel that passed its internal correctness check. Each configuration is run once per workload and returns one kernel, which the harness then evaluates on every declared configuration; the comparison therefore isolates what the optimization loop adds to the agent. The \lone{} sampling methods (best-of-$N$, iterative refinement, and Autocomp~\cite{hong2025autocomp}) are built around a per-sample budget rather than an agent session and are not re-run here. Configuration~(2) is the setting under which the \ltwo{} baselines were first exercised.

\paragraph{Setup.} All measurements are on a single TPU v6e chip (one TensorCore pair and two SparseCores visible to the job)~\cite{google2024trillium}. Baseline latencies are measured through the same harness and on the same host as candidates, immediately before each candidate, to control for drift. Both configurations use Gemini Argon. The budget is one agent session per workload (for MaxKernel, one five-iteration run), and the returned kernel is evaluated once on all of its configurations with JAX 0.11.0; we report device-side (XProf) speedups and give the host-timed variant alongside.

\FloatBarrier
\section{Results}
\label{sec:results}

Table~\ref{tab:main} summarizes both configurations on the 23 workloads, Table~\ref{tab:perworkload} gives the per-workload speedups behind it, and Figure~\ref{fig:perworkload} plots them. All speedups are measured against the expert kernel as described in Section~\ref{sec:eval}; a workload counts as correct only if every declared configuration passes. The raw per-configuration measurements are released with the paper.

\subsection{Aggregate Comparison}

\begin{table}[!htbp]
\centering
\small
\caption{Comparison of the two configurations on the 23-workload \ltwo{} suite. Correctness requires passing every declared configuration. $\mathrm{GM}^{\geq1}$ floors per-workload speedups at $1\times$ and counts incorrect workloads as $1\times$; $\mathrm{GM}$ is unfloored over correct workloads. Parity and win are defined in Section~\ref{sec:eval}; ``best single'' is the largest per-workload speedup. The upper block uses device-side (XProf) timing, the metric of record; the lower block re-times the same kernels end to end on the host.}
\label{tab:main}
\vspace{0.5em}
\footnotesize
\begin{tabular}{@{}l cccccc@{}}
\toprule
Configuration & \makecell{Correct\\(all cfgs)} & $\mathrm{GM}^{\geq1}$ & \makecell{$\mathrm{GM}$\\(correct)} & \makecell{Parity\\($\geq0.95\times$)} & \makecell{Win\\($\geq1.05\times$)} & \makecell{Best\\single} \\
\midrule
Antigravity baseline & 22/23 & 1.23\x{} & 1.24\x{} & 22/23 & 10/23 & 6.94\x{} \\
Antigravity + MaxKernel & 23/23 & 1.67\x{} & 1.67\x{} & 23/23 & 19/23 & 10.16\x{} \\
\midrule
\multicolumn{7}{@{}l}{\textit{Host-timed (end-to-end) variant of the same kernels}} \\
Antigravity baseline & 22/23 & 1.21\x{} & 1.22\x{} & 22/23 & 10/23 & 7.01\x{} \\
Antigravity + MaxKernel & 23/23 & 1.63\x{} & 1.63\x{} & 23/23 & 19/23 & 10.24\x{} \\
\bottomrule
\end{tabular}

\end{table}

\paragraph{The agent alone reproduces the expert; the loop beats it.} The Antigravity baseline returns a correct kernel on 22 of 23 workloads and is never more than 5\% slower than the expert, but it beats the expert on only 10 of them, for a floored geomean of 1.23\x{}. On the other 12 its kernel is within 5\% of the expert, and on five of those (3p, 59p, 61p, 62p, 63p) the measured speedup is within 1\% of 1.0\x{} on every configuration, indistinguishable from the expert kernel itself. The same agent inside MaxKernel is correct on all 23 workloads, beats the expert on 19, and reaches a geomean of 1.67\x{}. Over the 22 workloads both configurations completed, MaxKernel's kernel is faster than the baseline agent's by a geomean factor of 1.35\x{}: faster by more than 2\% on 16, within 2\% on five (8p, 11p, 58p, 59p, 62p), and 3\% slower on one (54p). The host-timed variant of every number agrees with the device-side one to within a few percent (lower block of Table~\ref{tab:main}), so the ordering does not depend on how the kernels were timed. The one baseline failure is 7p (ragged paged attention v2), whose returned file could not be evaluated: the harness raised an error before the comparison ran, so the attempt counts as neither compiled nor correct. MaxKernel's kernel for the same workload is correct and 1.82\x{} faster than the expert.

\begin{figure}[!htbp]
\centering
\includegraphics[width=\linewidth]{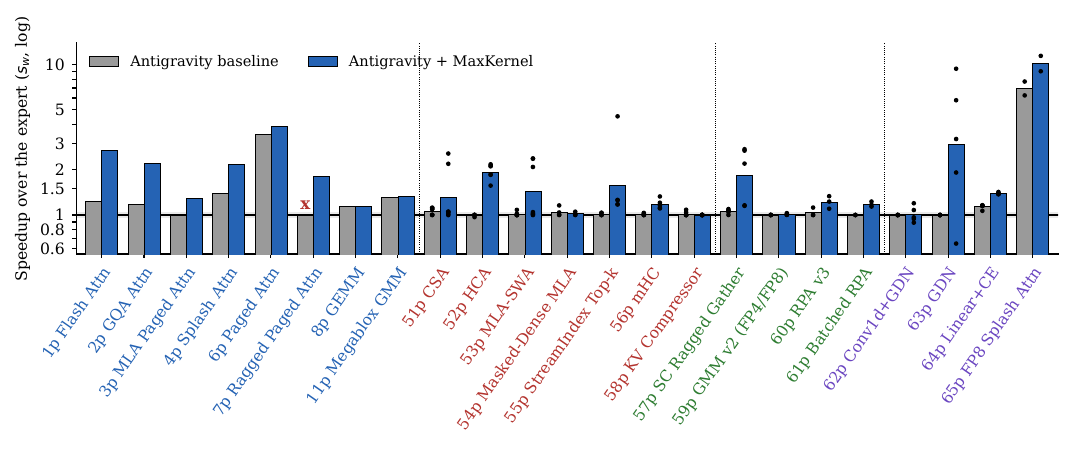}
\caption{\textbf{Per-workload speedup over the expert} (device-side timing, log scale) for the Antigravity baseline (grey) and Antigravity + MaxKernel (blue). Bars are the per-workload geomean $s_w$; dots are the individual configurations of multi-configuration workloads; the shaded band is the $\pm5\%$ parity zone, and the red cross marks the baseline agent's unevaluable 7p attempt. Label colours follow the families of Table~\ref{tab:catalogue}.}
\label{fig:perworkload}
\end{figure}

\begin{table}[!htbp]
\centering
\scriptsize
\setlength{\tabcolsep}{4pt}
\caption{Per-workload results. $s_w$ is the geometric mean over the workload's configurations of the device-side speedup over the expert; ``per-cfg range'' is the minimum and maximum over configurations (omitted for single-configuration workloads); the last column is the ratio of the two returned kernels' speedups. ``fail'' marks a returned kernel that could not be evaluated. Workloads are grouped by family (Table~\ref{tab:catalogue}).}
\label{tab:perworkload}
\begin{tabular}{@{}l c r l r l c@{}}
\toprule
 & & \multicolumn{2}{c}{Antigravity baseline} & \multicolumn{2}{c}{Antigravity + MaxKernel} & \\
\cmidrule(lr){3-4}\cmidrule(lr){5-6}
\textbf{Workload} & \textbf{Cfg} & $s_w$ & per-cfg range & $s_w$ & per-cfg range & \textbf{+MK / base} \\
\midrule
1p Flash Attn & 1 & 1.24 & --- & 2.69 & --- & 2.17 \\
2p GQA Attn & 1 & 1.18 & --- & 2.20 & --- & 1.86 \\
3p MLA Paged Attn & 1 & 1.00 & --- & 1.29 & --- & 1.29 \\
4p Splash Attn & 1 & 1.40 & --- & 2.16 & --- & 1.54 \\
6p Paged Attn & 1 & 3.45 & --- & 3.91 & --- & 1.13 \\
7p Ragged Paged Attn & 1 & fail & --- & 1.82 & --- & --- \\
8p GEMM & 1 & 1.14 & --- & 1.15 & --- & 1.00 \\
11p Megablox GMM & 1 & 1.32 & --- & 1.34 & --- & 1.02 \\
\addlinespace[2pt]
51p CSA & 7 & 1.06 & 1.00--1.12 & 1.31 & 1.00--2.56 & 1.23 \\
52p HCA & 6 & 0.99 & 0.97--1.00 & 1.93 & 1.57--2.17 & 1.94 \\
53p MLA-SWA & 7 & 1.01 & 1.00--1.08 & 1.44 & 1.00--2.38 & 1.42 \\
54p Masked-Dense MLA & 4 & 1.05 & 1.00--1.16 & 1.02 & 1.00--1.05 & 0.97 \\
55p StreamIndex Top-k & 5 & 1.01 & 1.00--1.03 & 1.58 & 1.18--4.53 & 1.56 \\
56p mHC & 5 & 1.01 & 1.00--1.03 & 1.18 & 1.11--1.33 & 1.17 \\
58p KV Compressor & 8 & 1.02 & 1.00--1.08 & 1.00 & 1.00--1.00 & 0.98 \\
\addlinespace[2pt]
57p SC Ragged Gather & 5 & 1.06 & 1.00--1.10 & 1.85 & 1.15--2.74 & 1.75 \\
59p GMM v2 (FP4/FP8) & 5 & 1.00 & 1.00--1.00 & 1.01 & 1.00--1.03 & 1.01 \\
60p RPA v3 & 3 & 1.04 & 1.00--1.12 & 1.22 & 1.10--1.33 & 1.17 \\
61p Batched RPA & 3 & 1.00 & 1.00--1.00 & 1.18 & 1.14--1.23 & 1.18 \\
\addlinespace[2pt]
62p Conv1d+GDN & 5 & 1.00 & 1.00--1.00 & 1.01 & 0.89--1.20 & 1.01 \\
63p GDN & 5 & 1.00 & 1.00--1.00 & 2.93 & 0.65--9.39 & 2.93 \\
64p Linear+CE & 6 & 1.14 & 1.07--1.16 & 1.39 & 1.37--1.42 & 1.22 \\
65p FP8 Splash Attn & 2 & 6.94 & 6.24--7.72 & 10.16 & 9.03--11.43 & 1.46 \\
\bottomrule
\end{tabular}

\end{table}

\paragraph{Where the two configurations differ.} Figure~\ref{fig:perworkload} and Table~\ref{tab:perworkload} show that the gap is not uniform. On the kernels nearest the roofline the two agree: the GEMM (1.14\x{} vs.\ 1.15\x{}), the Megablox grouped matmul (1.32\x{} vs.\ 1.34\x{}), and the FP4$\times$FP8 grouped matmul (1.00\x{} vs.\ 1.01\x{}) move by at most two percent, and on the KV compressor (58p) and masked-dense MLA (54p) the baseline agent's small gains (1.02\x{}, 1.05\x{}) are slightly larger than MaxKernel's (1.00\x{}, 1.02\x{}). Everywhere else MaxKernel's kernel is the faster one, by a factor between 1.13\x{} (paged attention) and 2.93\x{} (Gated DeltaNet) over the baseline agent's.

\subsection{Results by Family and by Feature}

\begin{table}[!htbp]
\centering
\small
\caption{Results by family and by feature for the Antigravity baseline (``base'') and Antigravity + MaxKernel (``+MK''). Families follow Table~\ref{tab:catalogue}; feature rows aggregate over the workloads that exercise each feature in Figure~\ref{fig:features}. Correct and Win are counts out of the subset size; speedups are device-side.}
\label{tab:family}
\vspace{0.5em}
\footnotesize
\begin{tabular}{@{}l c cc cc cc cc@{}}
\toprule
 & & \multicolumn{2}{c}{Correct} & \multicolumn{2}{c}{$\mathrm{GM}^{\geq1}$} & \multicolumn{2}{c}{$\mathrm{GM}$ (correct)} & \multicolumn{2}{c}{Win} \\
\cmidrule(lr){3-4}\cmidrule(lr){5-6}\cmidrule(lr){7-8}\cmidrule(lr){9-10}
Subset & \# & base & +MK & base & +MK & base & +MK & base & +MK \\
\midrule
A. Carried-over expert kernels & 8 & 7 & 8 & 1.34\x{} & 1.91\x{} & 1.40\x{} & 1.91\x{} & 6 & 8 \\
B. DeepSeek-V4 stack & 7 & 7 & 7 & 1.02\x{} & 1.32\x{} & 1.02\x{} & 1.32\x{} & 1 & 5 \\
C. Serving / MoE & 4 & 4 & 4 & 1.02\x{} & 1.28\x{} & 1.02\x{} & 1.28\x{} & 1 & 3 \\
D. Linear attention / loss / FP8 & 4 & 4 & 4 & 1.68\x{} & 2.54\x{} & 1.68\x{} & 2.54\x{} & 2 & 3 \\
\midrule
SparseCore workloads & 4 & 4 & 4 & 1.04\x{} & 1.40\x{} & 1.04\x{} & 1.40\x{} & 2 & 3 \\
Stateful in-place workloads & 7 & 7 & 7 & 1.01\x{} & 1.34\x{} & 1.01\x{} & 1.34\x{} & 0 & 5 \\
Multi-launch workloads & 7 & 7 & 7 & 1.02\x{} & 1.37\x{} & 1.02\x{} & 1.37\x{} & 1 & 5 \\
Packed / sub-16-bit workloads & 8 & 8 & 8 & 1.30\x{} & 1.67\x{} & 1.30\x{} & 1.67\x{} & 2 & 5 \\
Multi-configuration workloads & 15 & 15 & 15 & 1.17\x{} & 1.56\x{} & 1.17\x{} & 1.56\x{} & 4 & 11 \\
\bottomrule
\end{tabular}

\end{table}

Table~\ref{tab:family} breaks the comparison down. The baseline agent's speedup comes almost entirely from two families: the carried-over \lone{} kernels (1.34\x{}, six wins of eight) and the linear-attention/loss/FP8 family (1.68\x{}), where a single workload, the from-scratch FP8 splash attention task, contributes 6.94\x{}. On the DeepSeek-V4 stack and the serving kernels, the two families that carry the stateful, multi-launch, and SparseCore features, it is at parity: 1.02\x{} with one win in each. MaxKernel lifts every family and every feature subset, and the largest relative gains are on exactly the subsets the baseline agent could not move: stateful in-place workloads go from 1.01\x{} and no wins to 1.34\x{} and five wins of seven, multi-launch workloads from 1.02\x{} to 1.37\x{}, and SparseCore workloads from 1.04\x{} to 1.40\x{}. Multi-configuration workloads, which require a kernel to be fast on several shapes at once, go from 1.17\x{} to 1.56\x{} with eleven wins of fifteen. Correctness is not what separates the two: both configurations pass every SparseCore, stateful, multi-launch, and packed-format workload, so on \ltwo{} the feature set determines how much speed an agent finds, not whether it produces a valid kernel.

\subsection{Failure Analysis}

\begin{figure}[!htbp]
\centering
\includegraphics[width=\linewidth]{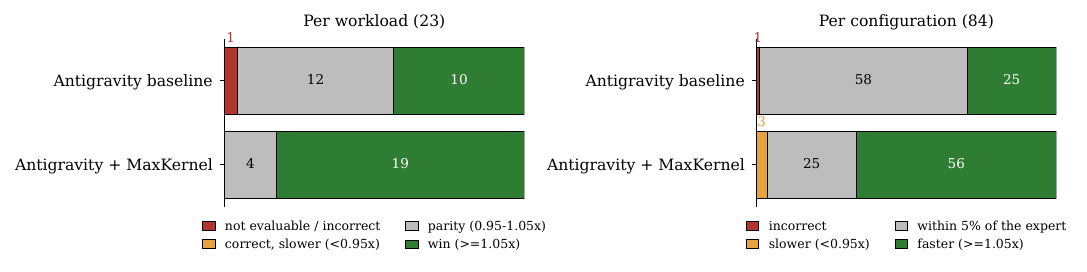}
\caption{\textbf{Outcome breakdown.} Left: each configuration's returned kernels classified per workload. Right: the same kernels classified per input configuration (84 in total), which exposes configurations that are slower than the expert inside a workload whose geomean is a win.}
\label{fig:failures}
\end{figure}

Figure~\ref{fig:failures} classifies every returned kernel. The gates that dominated \lone{}, compilation and correctness, are nearly absent here: of the 46 returned kernels, one (the baseline agent's 7p) could not be evaluated and the other 45 are numerically correct on every configuration. Neither configuration produced a kernel that passes the default configuration and fails another, so the shape-overfitting failure that the multi-configuration gate was designed to catch did not occur for correctness. It did occur for performance. Three of MaxKernel's 84 per-configuration results are more than 5\% slower than the expert inside a workload whose geomean is at or above parity: one Gated DeltaNet configuration runs at 0.65\x{} inside a workload that averages 2.93\x{} (its other four configurations are 1.9--9.4\x{}), and two of the five causal-conv1d configurations run at 0.89\x{} and 0.94\x{} inside a workload that averages 1.01\x{}. A kernel tuned on the loop's own measurements can therefore trade one shape against another, and the per-configuration view is what makes the trade visible. The baseline agent has no such configuration, because it rarely changes the kernel enough to be slower anywhere; its lowest per-configuration value, 0.97\x{} on HCA, is inside the parity band. At the workload level no correct kernel from either configuration is slower than the expert, and the honest reading of the baseline agent's 22 correct kernels is that 12 of them reproduce the expert rather than improve on it.

\subsection{Where Agents Beat the Expert}

Read against the headroom catalogue of Section~\ref{sec:headroom}, the wins fall where the catalogue said slack was. The largest is on the one task with no expert kernel: on FP8 splash attention (65p), whose reference dequantizes to f32 in XLA and unrolls 528 block pairs, both configurations beat the reference by a wide margin, 6.94\x{} and 10.16\x{}. Next come the kernels whose catalogued headroom is algorithmic. On Gated DeltaNet (63p), where the expert's prefill path is purely recurrent and the catalogue notes that no chunked algorithm is implemented, the baseline agent returns the expert's speed on every configuration while MaxKernel reaches 2.93\x{}, with 5.8\x{} and 9.4\x{} on two configurations and the 0.65\x{} regression on a third. On HCA (52p), whose \code{TODO} asks for batched decode queries, MaxKernel reaches 1.94\x{} where the baseline agent measured 0.99\x{}. The third group is wrapper-level and tiling waste around a good kernel: the two splash-attention baselines that repeat K/V in HBM for GQA (2p, 4p) improve from 1.18\x{} and 1.40\x{} to 2.20\x{} and 2.16\x{}; flash attention (1p), whose 2048-wide blocks skip one major block in four, improves from 1.24\x{} to 2.69\x{}; the fused cross-entropy (64p), whose block heuristic re-streams the vocabulary projection, improves from 1.14\x{} to 1.39\x{} uniformly across its six configurations; the SparseCore ragged gather (57p), with its documented DMA bubble and 2\x{} over-fetch, improves from 1.06\x{} to 1.85\x{}; and the StreamIndex top-$k$ (55p) improves from 1.01\x{} to 1.58\x{}, almost entirely through a 4.5\x{} gain on one of its five configurations. The largest win on a carried-over kernel is paged attention (6p), for which the catalogue lists five independent inefficiencies (DMA-issue-bound page copies, f32 upcasts, $M$=8 matmuls, a per-step divide, an unexploited identity page table): the baseline agent already reaches 3.45\x{} and MaxKernel 3.91\x{}. Where the catalogue found little, the agents found little: the GEMM, the FP4$\times$FP8 grouped matmul, the KV compressor, and masked-dense MLA all end within 3\% of where the baseline agent left them, and three of the four within 5\% of the expert. We have not audited every winning kernel against the specific catalogue item it exploits; the magnitudes above are consistent with the catalogued mechanisms but do not by themselves establish them.

\FloatBarrier
\section{What Makes \ltwo{} Hard, and Where the Headroom Is}
\label{sec:headroom}

Expert kernels are not uniformly optimal. In preparing \ltwo{} we read every baseline and recorded, for each, the properties that make it hard to modify and the specific inefficiencies that remain. Tables~\ref{tab:headroom} and~\ref{tab:headroom2} summarize both. We publish this catalogue for two reasons. It is the prior against which per-workload results should be read: an agent that reaches 1.0\x{} on the GEMM has matched a kernel within a few percent of the roofline, whereas an agent that reaches 1.0\x{} on the recurrent Gated DeltaNet has left a well-known algorithmic improvement on the table. And it is a specification of the kind of reasoning \ltwo{} is designed to test: recognizing that a wrapper materializes a tensor the kernel could index, that a tile size wastes a third of a dimension, that a tuned parameter was never tuned for this shape, or that a \code{TODO} in the source describes exactly the optimization that would pay off.

\begin{table}[!tp]
\centering
\scriptsize
\setlength{\tabcolsep}{3pt}
\renewcommand{\arraystretch}{1.05}
\caption{What each \ltwo{} baseline demands of a candidate, and the documented headroom that remains in it (families A and B; families C and D in Table~\ref{tab:headroom2}). ``Difficulty'' lists the mechanisms a correct candidate must reproduce; ``Headroom'' lists inefficiencies visible in the baseline source, including the authors' own \code{TODO}s. Headroom is stated as a property of the code, not as a measured speedup.}
\label{tab:headroom}
\begin{tabular}{@{}L{0.9cm} L{6.3cm} L{8.4cm}@{}}
\toprule
\textbf{ID} & \textbf{Difficulty (what must be reproduced)} & \textbf{Headroom (what the expert left)} \\
\midrule
1p  & Causal block skipping with an index map that redirects skipped DMAs; lane-replicated $(m,\ell)$ scratch; unrolled inner KV loop. & With \code{block\_q} = \code{block\_k\_major} = 2048 on $S$=4096, skipping removes 1 of 4 major blocks instead of $\approx$50\% of the work; the accumulator is renormalized every 1024-wide sub-step; the $2048\times1024$ f32 score tile spills through VMEM. \\
2p, 4p & Mask-info driven iteration space (\code{data\_next}, \code{block\_mask}, \code{mask\_next}); $(m,\ell,o)$ carried as resident outputs; \code{vmap} over batch. & The wrapper materializes K/V with \code{jnp.repeat} (2\x512\,MiB for 2p, 2\x256\,MiB for 4p) although the kernel supports native GQA head indexing; the PV matmul runs in f32; 2p transposes BSHD$\leftrightarrow$BHSD outside the kernel; the 2\x2 block grid gives coarse causal skipping. \\
3p  & Fully manual DMA with 7 scalar-prefetched arrays including mutable semaphore-slot state; dynamic grid of one step per sequence; packed new-KV write-back with word-alignment shifts. & Serial single-core grid over 128 sequences; the prefill/mixed paths are dead for the decode-only trace; the new-KV packing path executes for every sequence's block containing the new token. \\
6p  & \code{MultiPageAsyncCopyDescriptor} issuing one DMA per page; cross-(sequence, head) prefetch of the next block; mutable \code{buffer\_index}/\code{init\_flag} SMEM state. & 256 four-kilobyte DMAs per block are DMA-issue bound; K/V/q are upcast to f32; $M$=8 matmuls use a small fraction of the MXU; the normalization divide runs every step; the identity page table is unexploited. \\
7p  & Nested \code{while\_loop}s over sequences overlapping a 64-token query block; strided-load unpacking of interleaved K/V heads; masked stores for the active sequence. & Block sizes are annotated as inherited from a uniform workload and never retuned for the ragged trace; each 512-token prefill re-streams its KV eight times (one per 64-token query block), $\approx$1.1\,GB of traffic against $\approx$0.5\,GB ideal; decode rows run $M$=8 matmuls against 1024-token KV blocks. \\
8p  & Three-level tiled matmul with f32 VMEM accumulator and \code{pl.when} init. & Within a few percent of roofline at $\approx$3.6\,kFLOP/byte; only the per-$k$-step output cast and the accumulator read-modify-write remain. \\
11p & Scalar-prefetched group metadata (\code{group\_offsets}, \code{group\_ids}, \code{m\_tile\_ids}); masked stores for tiles shared by two experts; K-remainder masking. & $t_n$=1024 on $N$=1536 pads the second $n$-tile by a third (wasted DMA and MXU work); the output is f32 (201\,MB vs.\ 100\,MB in bf16); each expert's 12.6\,MB weight is streamed for 256 rows; uniform group sizes make the ragged bookkeeping unnecessary. \\
\midrule
51p & SparseCore gather with four concurrent indirect-DMA streams; FP8 + e8m0 dequant via 32-bit shifts and a one-hot MXU broadcast; artificial data dependency to force MXU/VPU interleaving; online-softmax merge with SWA partials and sinks. & \code{TODO}: skip the gather for $-1$ padding tokens (the first prefill chunk pads $\geq$75\% of each row); the authors report 30\%+ degradation from gather hot-spotting on short prefills and suggest sorting sequences by length; the dequant cannot be amortized across queries. \\
52p & Per-sequence grid with $(\ell,m,\mathrm{acc})$ initialized from the SWA partials; bf16-in-bytes cache. & \code{TODO}: batch decode queries (256 grid steps each with a $\leq$128-column matmul); a 16-page block holds 128 slots of which at most 72 are valid. \\
53p & Unsigned-comparison window test; window DMAs spanning $b_{kv}+1$ pages; in-kernel page-granular cache write-back; batched 32-sequence decode kernel; unnormalized $(o,\ell,m)$ output contract. & In prefill, more than half of each $QK^{\top}$ block is masked away by the 128-token window; byte-interleaved bf16 storage costs an unpack per tile. \\
54p & SparseCore \code{store\_scatter} mask build; dense ragged attention with additive mask and NaN guards for overlaid caches. & The \code{int32} mask costs 4 bytes per key per token (10\,MB at prefill); in decode, the full compressed KV (2304 rows) is dequantized per sequence although only $k$ rows contribute. \\
55p & FP8 indexer scoring with per-head weights and e8m0 scales; f32 score rows round-tripped through HBM; two-stage exact top-$k$ across 32 SparseCore subcores; order-free output. & \code{TODO}: sort decode sequences by length so a batch of eight does not pay for its longest member; \code{TODO}: batch speculative-decoding queries; the disabled early-exit path when $k\geq$ visible length. \\
56p & Exact three-pass bf16 split GEMM with \code{reduce\_precision}; Sinkhorn-normalized stream mixing; VMEM-resident weights; megacore-parallel grid. & The $N$=24 projection runs three passes on an MXU built for $N$=256; the kernel is bound by streaming the four residual streams (117\,MB each way at 2048 tokens). \\
58p & Custom \code{BufferedRef}s issuing per-token whole-page state DMAs; byte-level window gather; FP8 + e8m0 quantization with power-of-two scales; read-modify-write of packed rows shared by several slots. & For CSA, two 128\,KiB pages are fetched per boundary token to use 8\,KiB of window (about 3\% useful bytes); HCA fetches nine pages per token; the kernel is vectorized over only four tokens per step. \\
\bottomrule
\end{tabular}
\end{table}

\begin{table}[!tp]
\centering
\scriptsize
\setlength{\tabcolsep}{3pt}
\renewcommand{\arraystretch}{1.12}
\caption{Difficulty and documented headroom of the \ltwo{} baselines, continued (families C and D).}
\label{tab:headroom2}
\begin{tabular}{@{}L{0.9cm} L{6.3cm} L{8.4cm}@{}}
\toprule
\textbf{ID} & \textbf{Difficulty (what must be reproduced)} & \textbf{Headroom (what the expert left)} \\
\midrule
57p & \code{VectorSubcoreMesh} kernel; indirect \code{BlockSpec} gather over 32-bit words holding two packed bf16 rows; SparseCore vector-unit unpack; dynamic $[\text{start},\text{end})$ range from SMEM. & \code{TODO}: the nested \code{emit\_pipeline} design has a DMA bubble when the inner pipeline restarts; every fetched word carries one wanted and one unwanted row (2\x{} over-fetch). \\
59p & In-kernel metadata build; \code{BoundedSlice} dynamic-size DMAs; triple-buffered weights; \code{lax.switch} M-bucketing; on-the-fly FP8 row quantization; priority DMA zero-fill of non-local rows. & No outer grid, so no megacore sharding; 32--64 tokens per local expert leave the fp8\x fp4 MXU path weight-streaming bound; bf16 accumulation and double quantization motivate the $0.1$ tolerance. \\
60p & Three case-specialized kernels with separate fetch/compute block sizes; kv-packed five-dimensional cache with strided-load unpacking; bank-conflict stride padding; fused cache insert; cross-head software pipelining; mutable SMEM DMA state. & The 4{,}300-line tuned-block-size table is never consulted by the head-dim-128 path (defaults are documented as ``not necessarily optimal''); the per-sequence loop is sequential on one core; decode issues 256 page DMAs per 4096-token block; \code{TODO}s on SMEM reduction and megacore support. \\
61p & Scalar-only schedule kernel emitting SMEM DMA tables; lane-batched \code{dot\_general} over eight sequences; triple-buffered custom \code{BufferedRef}s with lookahead; dynamic-size schedule transfer. & Marked ``experimental and not fully tested''; four kernel launches per layer including an empty mixed-case pair; no chunked-prefill kernel; unconditional per-step normalization in decode. \\
\midrule
62p & Two-phase dispatch (batched decode, per-sequence chunked prefill) under \code{lax.cond}; custom \code{BufferedRef}s with conditional ragged state DMAs; compact-layout f32 conv1d; chunked WY-form GDN with blockwise triangular solve. & \code{TODO}: support bf16 (all inputs are upcast to f32 in XLA before the kernel); batched mode supports only one sequence per tile; fixed overhead of two launches plus XLA metadata dominates at these FLOP counts. \\
63p & Chunk-index scalar kernel; decode and recurrent kernels with manual double-buffered state DMA across sequence boundaries; stale-slot zeroing; dynamic grid to skip empty phases. & The prefill path is purely recurrent (token-by-token, $M$=1 matvecs that re-push the $128\times128$ state as MXU weights every token); no chunked algorithm is implemented although the comments reference one; single core. \\
64p & \code{pl.kernel} over a TensorCore mesh; \code{BoundedSlice} ragged edges; online log-sum-exp across vocabulary blocks; VMEM-model block heuristic. & The heuristic picks the smallest batch block $\geq$1024, so the 1--1.9\,GB weight is re-streamed $B/1024$ times (4--8\x); a $[b,v]$ one-hot is materialized per block. \\
65p & (Reference only.) Block-tiled online softmax in \code{jnp}; FP8 inputs with per-token scales. & No Pallas kernel exists: the reference dequantizes to f32 in XLA (1.6\,GB of materialized tensors), repeats K/V for GQA, and unrolls 528 block pairs; the task is to write the kernel, using 4p as a template and folding scales into the score and value paths. \\
\bottomrule
\end{tabular}
\end{table}

Four themes recur across the catalogue.

\paragraph{Wrapper-level waste around a good kernel.} Several experts wrote an excellent kernel and a wasteful wrapper: the splash attention baselines repeat K/V in HBM for GQA that the kernel indexes natively; RPA~v3 transposes queries in XLA with a \code{TODO} to fuse it; Gated DeltaNet 62p upcasts every input to f32 before the kernel. These are the easiest wins and test whether an agent reads the whole file.

\paragraph{Tile and block parameters tuned for a different shape.} The grouped matmul pads a third of its $N$ dimension, ragged paged attention v2 carries block sizes inherited from a uniform workload, RPA~v3 ignores its own tuning table for head dimension 128, and the cross-entropy heuristic re-streams the vocabulary projection several times. An autotuner with access to the harness can find many of these, which is one reason we evaluate an agentic loop with tool access.

\paragraph{Algorithmic choices below the state of the art.} The recurrent Gated DeltaNet never uses the chunked algorithm~\cite{yang2024deltanet, dao2024mamba2}; HCA does not batch decode queries; the KV compressor fetches whole pages for narrow windows. These require the agent to know the literature, not just the hardware.

\paragraph{Kernels near the roofline.} The GEMM, the bf16 attention kernels in their inner loops, and the fused cross-entropy at large vocabulary leave little. On these, 1.0\x{} is the correct answer, and an agent that reports 1.3\x{} should be suspected of breaking the contract (for example, by skipping configurations or by returning an unnormalized output).

\FloatBarrier
\section{Discussion, Limitations, and Future Work}
\label{sec:discussion}

\paragraph{What \ltwo{} measures that \lone{} could not.} \lone{} showed that documentation closes most of the correctness gap on Pallas and that search converts correctness into speed. Both conclusions were drawn against XLA, which does not exploit scalar prefetch, manual DMA, SparseCore offload, or cross-step state. \ltwo{} asks whether agents can \emph{edit} code that does. The failure analysis distinguishes samples that are wrong on the default configuration from samples that are wrong only on another configuration, so that overfitting to the measured shape is visible, and the per-feature breakdown shows whether SparseCore, in-place, and multi-launch kernels are solved at all.

\paragraph{Baselines as moving targets.} Production kernels change. We pin the \ltwo{} baselines to the inlined sources in the released repository and version them; future revisions of \ltwo{} may promote improved kernels, agent-written or human-written, to baselines, in which case prior results remain comparable through the pinned version.

\paragraph{Limitations.} All workloads run on a single TPU v6e chip, and multi-chip collectives remain out of scope. The 65p reference is not a Pallas kernel, and we report it separately. The DeepSeek-V4 configurations exercise either pure decode or pure prefill; no configuration mixes both in one batch, although the kernels support it. The Gated DeltaNet dimensions are a plausible tensor-parallel shard of a published layer rather than a named checkpoint. Operational intensity in Figure~\ref{fig:roofline} is a lower bound for paged workloads. FLOP conventions differ across baselines (FP8 splash halves for causality; bf16 splash does not), so utilization figures should be compared within a workload, not across workloads. Finally, the headroom catalogue is a reading of the code, not a measurement; where we list a \code{TODO}, we have not verified that implementing it yields a speedup. The agent results are one run per workload with one model and one agent harness; they carry run-to-run variance that we have not quantified, and the comparison isolates the contribution of the MaxKernel loop rather than ranking models.

\paragraph{Future work.} The immediate extensions are a mixed prefill/decode DeepSeek-V4 configuration, a chunked Gated DeltaNet reference that would turn 63p's headroom item into a stronger baseline, and FP8 KV variants of ragged paged attention, which the v3 kernel already supports. Beyond the single chip, the \lone{} roadmap toward tensor-, pipeline-, and expert-parallel kernels applies unchanged, and the expert-parallel grouped matmul of 59p, which already models the local-expert shard and the zero-fill of remote rows, is the natural seed. \ltwo{} correctness and latency signals are usable as rewards; an expert-baselined benchmark is a sharper reward than a compiler-baselined one because the gradient does not vanish at the compiler's performance.

\section{Conclusion}

\ltwo{} asks the question that determines whether autonomous kernel optimization matters for accelerator programming: not whether an agent can beat the compiler, but whether it can beat the engineer. We raise the baseline of every task to a production Pallas kernel, extend the suite to the DeepSeek-V4 attention stack, the current vLLM TPU serving kernels, quantized mixture-of-experts, SparseCore gather, Gated DeltaNet, and fused cross-entropy, and require correctness on every configuration a serving system would present. The baselines span 42K lines of expert code and exercise SparseCore, sub-byte formats, stateful caches, and hand-rolled DMA pipelines. We characterize the suite, document where each expert left headroom, and release the workloads, manifests, and harness. On this suite a general-purpose coding agent alone reproduces the expert on 22 of 23 workloads but beats it on only 10, for a floored geomean of 1.23\x{}; the same agent inside the MaxKernel loop is correct on all 23, beats the expert on 19, and reaches 1.67\x{}. The frontier of autonomous kernel engineering on TPU is therefore no longer whether an agent can edit a production kernel without breaking it, but whether its harness makes it measure, profile, and iterate.

\section*{Acknowledgements}
We thank the authors of the upstream JAX Pallas TPU kernels, Tokamax, and the vLLM TPU backend, whose kernels form the \ltwo{} baselines.

\FloatBarrier
\bibliographystyle{plainnat}
\bibliography{jaxbench_level2}

\appendix

\section{Per-Configuration Catalogue}
\label{app:configs}

Tables~\ref{tab:cfg-a}--\ref{tab:cfg-d} list every declared input configuration. Dimensions are those used by \code{create\_inputs}; FLOPs are \code{get\_flops()} where present. ``Input footprint'' is the total size of the tensors returned by \code{create\_inputs}, which for paged workloads includes the full cache allocation.

\begin{table}[!htbp]
\centering
\scriptsize
\setlength{\tabcolsep}{3.5pt}
\caption{Per-workload summary. $^\dagger$Analytic estimate (3p defines no \code{get\_flops}).}
\label{tab:cfg-summary}
\begin{tabular}{@{}l r c l l@{}}
\toprule
\textbf{Workload} & \textbf{Lines} & \textbf{Cfg} & \textbf{FLOPs per call (min--max)} & \textbf{Input footprint (min--max)} \\
\midrule
1p Flash Attn & 1,813 & 1 & 2.20~T & 805~MB \\
2p GQA Attn & 2,641 & 1 & 4.40~T & 604~MB \\
3p MLA Paged Attn & 1,615 & 1 & 328.6~G$^\dagger$ & 1.57~GB \\
4p Splash Attn & 2,638 & 1 & 2.20~T & 336~MB \\
6p Paged Attn & 765 & 1 & 8.6~G & 1.07~GB \\
7p Ragged Paged Attn & 1,016 & 1 & 366.2~G & 1.14~GB \\
8p GEMM & 152 & 1 & 3.85~T & 604~MB \\
11p Megablox GMM & 877 & 1 & 412.3~G & 1.88~GB \\
51p CSA & 1,509 & 7 & 1.1~G--274.9~G & 8~MB--530~MB \\
52p HCA & 1,211 & 6 & 33.6~M--17.2~G & 4~MB--270~MB \\
53p MLA-SWA & 2,040 & 7 & 536.9~M--34.4~G & 23~MB--2.52~GB \\
54p Masked-Dense MLA & 1,439 & 4 & 1.1~G--549.8~G & 8~MB--530~MB \\
55p StreamIndex Top-k & 1,694 & 5 & 67.1~M--34.4~G & 1~MB--153~MB \\
56p mHC & 697 & 5 & 59.8~M--3.3~G & 3~MB--150~MB \\
57p SC Ragged Gather & 430 & 5 & 0 (gather) & 4~MB--235~MB \\
58p KV Compressor & 2,262 & 8 & 47~K--1.5~M & 0~MB--5.37~GB \\
59p GMM v2 (FP4/FP8) & 1,672 & 5 & 1.1~G--60.1~G & 25~MB--705~MB \\
60p RPA v3 & 8,903 & 3 & 1.1~G--366.2~G & 138~MB--1.16~GB \\
61p Batched RPA & 2,930 & 3 & 1.1~G--4.0~G & 1.07~GB--1.08~GB \\
62p Conv1d+GDN & 2,829 & 5 & 34.3~M--4.4~G & 18~MB--60~MB \\
63p GDN & 1,932 & 5 & 33.6~M--4.3~G & 18~MB--60~MB \\
64p Linear+CE & 950 & 6 & 68.8~G--8.61~T & 69~MB--1.91~GB \\
65p FP8 Splash Attn & 310 & 2 & 549.8~G--1.10~T & 104~MB--173~MB \\
\bottomrule
\end{tabular}

\end{table}

\begin{table}[!htbp]
\centering
\scriptsize
\setlength{\tabcolsep}{3.5pt}
\caption{Family A: carried-over expert kernels (one configuration each). Block parameters are the \lone{} autotuned values.}
\label{tab:cfg-a}
\begin{tabular}{@{}L{0.5cm} L{4.5cm} L{5.4cm} L{4.9cm}@{}}
\toprule
\textbf{ID} & \textbf{Configuration} & \textbf{Dimensions} & \textbf{Baseline block parameters} \\
\midrule
1p  & \code{pallas\_flash\_attention\_llama70b} & $B$4, $S$4096, $H$64, $D$128, bf16 & \code{block\_q} 2048, \code{block\_k\_major} 2048, \code{block\_k} 1024 \\
2p  & \code{llama3\_405b\_gqa\_optimized} & $B$4, $S$4096, $H_q$128, $H_{kv}$8, $D$128 & \code{block\_q} 2048, \code{block\_kv} 2048, \code{block\_kv\_compute} 1024 \\
3p  & \code{MLA} & 128 seqs, $q$ 1, kv 9216, page 256, 128 heads, latent 512, rope 64 & \code{num\_kv\_pages\_per\_block} 16, \code{num\_queries\_per\_block} 4, VMEM 100\,MiB \\
4p  & \code{pallas\_splash\_attention\_llama70b} & $B$4, $S$4096, $H_q$64, $H_{kv}$8, $D$128 & \code{block\_q} 2048, \code{block\_kv} 2048, \code{block\_kv\_compute} 1024 \\
6p  & \code{pallas\_paged\_attention\_llama70b} & 64 seqs, $H_q$64, $H_{kv}$8, $D$128, page 16, 256 pages/seq & \code{pages\_per\_compute\_block} 128 \\
7p  & \code{pallas\_ragged\_paged\_\allowbreak attention\_llama70b} & 4096 tokens, 64 slots (56 active: 48\x1 + 7\x512 + 464), $H_q$64, $H_{kv}$8, $D$128, page 16 & \code{num\_kv\_pages\_per\_block} 64, \code{num\_queries\_per\_block} 64, VMEM 32\,MiB \\
8p  & \code{pallas\_matmul\_llama70b} & $M$8192, $K$8192, $N$28672, bf16 & \code{block\_shape} (1024, 2048), \code{block\_k} 1024 \\
11p & \code{pallas\_megablox\_gmm\_qwen3\_235b} & $M$32768, $K$4096, $N$1536, 128 experts (256 rows each) & \code{tiling} (256, 1024, 1024), f32 output \\
\bottomrule
\end{tabular}
\end{table}

\begin{table}[!tp]
\centering
\scriptsize
\setlength{\tabcolsep}{3pt}
\renewcommand{\arraystretch}{1.08}
\caption{Family B: DeepSeek-V4 stack. $B$ = sequences, $q$ = query tokens per sequence, kv = raw (uncompressed) context length, $H$ = query heads (latent head dim 512 throughout), $k$ = top-$k$. ``Mode'' is the \code{distribution} routing: D = decode, P = prefill (routed through the mixed path).}
\label{tab:cfg-b}
\begin{tabular}{@{}L{0.5cm} L{4.1cm} L{1.4cm} L{6.6cm} R{1.3cm} C{0.7cm}@{}}
\toprule
\textbf{ID} & \textbf{Configuration} & \textbf{Model} & \textbf{Dimensions} & \textbf{FLOPs} & \textbf{Mode} \\
\midrule
51p & \code{decode\_small} & V4 & $B$16, $q$1, kv1024, $H$128, $k$256, page 256 & 1.07\,G & D \\
    & \code{dsv4\_pro\_decode} & V4-Pro & $B$256, $q$1, kv9216, $H$128, $k$1024, page 1024 & 68.7\,G & D \\
    & \code{dsv4\_pro\_prefill\_chunk\_first} & V4-Pro & $B$1, $q$1024, kv1024, $H$128, $k$1024 & 274.9\,G & P \\
    & \code{dsv4\_pro\_prefill\_chunk\_last} & V4-Pro & $B$1, $q$1024, kv8192, $H$128, $k$1024 & 274.9\,G & P \\
    & \code{dsv4\_flash\_decode} & V4-Flash & $B$256, $q$1, kv9216, $H$64, $k$512 & 17.2\,G & D \\
    & \code{dsv4\_flash\_prefill\_chunk\_first} & V4-Flash & $B$1, $q$1024, kv1024, $H$64, $k$512 & 68.7\,G & P \\
    & \code{dsv4\_flash\_prefill\_chunk\_last} & V4-Flash & $B$1, $q$1024, kv8192, $H$64, $k$512 & 68.7\,G & P \\
\midrule
52p & \code{decode\_small} & V4 & $B$16, $q$1, kv1024 (kv$_c$ 8), $H$128 & 33.6\,M & D \\
    & \code{dsv4\_pro\_decode} & V4-Pro & $B$256, $q$1, kv9216 (kv$_c$ 72), $H$128 & 4.8\,G & D \\
    & \code{dsv4\_pro\_prefill\_chunk\_first} & V4-Pro & $B$1, $q$1024, kv1024 (kv$_c$ 8), $H$128 & 2.1\,G & P \\
    & \code{dsv4\_pro\_prefill\_chunk\_last} & V4-Pro & $B$1, $q$1024, kv8192 (kv$_c$ 64), $H$128 & 17.2\,G & P \\
    & \code{dsv4\_flash\_decode} & V4-Flash & $B$256, $q$1, kv9216, $H$64 & 2.4\,G & D \\
    & \code{dsv4\_flash\_prefill\_chunk\_last} & V4-Flash & $B$1, $q$1024, kv8192, $H$64 & 8.6\,G & P \\
\midrule
53p & \code{decode\_small} & V4 & $B$16, $q$1, kv1024, $H$128, window 128 & 536.9\,M & D \\
    & \code{dsv4\_pro\_decode\_b64} & V4-Pro & $B$64, $q$1, kv8192, $H$128 & 2.1\,G & D \\
    & \code{dsv4\_pro\_decode\_b256} & V4-Pro & $B$256, $q$1, kv9216, $H$128 (2.5\,GB cache) & 8.6\,G & D \\
    & \code{dsv4\_pro\_prefill\_short} & V4-Pro & $B$1, $q$1024, kv1024, $H$128 & 34.4\,G & P \\
    & \code{dsv4\_pro\_prefill\_deep} & V4-Pro & $B$1, $q$1024, kv8192, $H$128 & 34.4\,G & P \\
    & \code{dsv4\_flash\_decode} & V4-Flash & $B$256, $q$1, kv9216, $H$64 & 4.3\,G & D \\
    & \code{dsv4\_flash\_prefill} & V4-Flash & $B$1, $q$1024, kv8192, $H$64 & 17.2\,G & P \\
\midrule
54p & \code{decode\_small} & V4 & $B$16, $q$1, kv1024, $H$128, $k$256 & 1.07\,G & D \\
    & \code{decode\_b256\_kv9k} & V4 & $B$256, $q$1, kv9216, $H$128, $k$1024 & 154.6\,G & D \\
    & \code{prefill\_chunk\_first} & V4 & $B$1, $q$1024, kv1024, $H$128, $k$1024 & 68.7\,G & P \\
    & \code{prefill\_chunk\_last} & V4 & $B$1, $q$1024, kv8192, $H$128, $k$1024 & 549.8\,G & P \\
\midrule
55p & \code{topk\_small} & V4 & $B$16, $q$1, kv1024, $k$256, 64 idx heads \x 128 & 67.1\,M & D \\
    & \code{flash\_decode\_k512} & V4-Flash & $B$256, $q$1, kv9216, $k$512 & 9.7\,G & D \\
    & \code{pro\_decode\_k1024} & V4-Pro & $B$256, $q$1, kv9216, $k$1024 & 9.7\,G & D \\
    & \code{flash\_prefill\_k512} & V4-Flash & $B$1, $q$1024, kv8192, $k$512 & 34.4\,G & P \\
    & \code{pro\_prefill\_k1024} & V4-Pro & $B$1, $q$1024, kv8192, $k$1024 & 34.4\,G & P \\
\midrule
56p & \code{dsv4\_pro\_decode} & V4-Pro & $T$256, $H$7168, 4 streams, token block 32 & 418.4\,M & -- \\
    & \code{dsv4\_pro\_prefill} & V4-Pro & $T$2048, $H$7168 & 3.3\,G & -- \\
    & \code{dsv4\_flash\_decode} & V4-Flash & $T$256, $H$4096, token block 64 & 239.1\,M & -- \\
    & \code{dsv4\_flash\_prefill} & V4-Flash & $T$2048, $H$4096 & 1.9\,G & -- \\
    & \code{mhc\_small} & V4 & $T$128, $H$2048 & 59.8\,M & -- \\
\midrule
58p & \code{csa\_small} & V4 & CSA, $B$16, $d$512, ratio 4, overlap, prefill (4 boundary tokens) & 47\,K & P \\
    & \code{csa\_decode\_small} & V4 & CSA, $B$16, decode, history 64 & 47\,K & D \\
    & \code{csa\_prefill\_bs512} & V4 & CSA, $B$512, prefill (128 boundary tokens) & 1.5\,M & P \\
    & \code{csa\_decode\_bs512} & V4 & CSA, $B$512, decode, history 1024 (5.4\,GB cache) & 1.5\,M & D \\
    & \code{hca\_prefill\_bs512} & V4 & HCA, $B$512, $d$512, ratio 128, prefill & 532\,K & P \\
    & \code{hca\_decode\_bs512} & V4 & HCA, $B$512, decode, history 1024 (2.1\,GB cache) & 532\,K & D \\
    & \code{csa\_indexer\_prefill\_bs512} & V4 & Indexer, $B$512, $d$128, ratio 4, prefill & 410\,K & P \\
    & \code{csa\_indexer\_decode\_bs512} & V4 & Indexer, $B$512, decode, history 1024 (1.1\,GB cache) & 410\,K & D \\
\bottomrule
\end{tabular}
\end{table}

\begin{table}[!tp]
\centering
\scriptsize
\setlength{\tabcolsep}{3pt}
\renewcommand{\arraystretch}{1.08}
\caption{Families C and D: serving / MoE kernels and linear attention, loss, FP8 attention.}
\label{tab:cfg-d}
\begin{tabular}{@{}L{0.5cm} L{3.7cm} L{2.0cm} L{7.0cm} R{1.5cm}@{}}
\toprule
\textbf{ID} & \textbf{Configuration} & \textbf{Model} & \textbf{Dimensions} & \textbf{FLOPs} \\
\midrule
57p & \code{dsv4\_pro\_b8192\_h7168} & V4-Pro & $x$ (8192, 7168) bf16, 8192 indices & 0 (235\,MB moved) \\
    & \code{dsv4\_flash\_b8192\_h4096} & V4-Flash & $x$ (8192, 4096), 8192 indices & 0 (134\,MB) \\
    & \code{gather\_b2048\_h4096} & vLLM-SC & $x$ (2048, 4096), 2048 indices & 0 (34\,MB) \\
    & \code{gather\_b16k\_h7168} & V4 & $x$ (16384, 7168), 16384 indices & 0 (470\,MB) \\
    & \code{gather\_small} & vLLM-SC & $x$ (1024, 2048), 1024 indices & 0 (8\,MB) \\
\midrule
59p & \code{gmm\_small} & -- & $M$2048, $K$2048, $N$1024, 64 experts / 8 local, FP4 w, FP8 act & 1.07\,G \\
    & \code{dsv4\_pro\_16k} & V4-Pro & $M$16384, $K$7168, $N$4096, 256 / 16 local, top-8 & 60.1\,G \\
    & \code{dsv4\_pro\_8k} & V4-Pro & $M$8192, $K$7168, $N$4096, 256 / 16 & 30.1\,G \\
    & \code{dsv4\_flash\_16k} & V4-Flash & $M$16384, $K$4096, $N$2048, 256 / 16 & 17.2\,G \\
    & \code{dsv4\_flash\_8k} & V4-Flash & $M$8192, $K$4096, $N$2048, 256 / 16 & 8.6\,G \\
\midrule
60p & \code{llama3\_70b\_mixed} & Llama-3.1-70B & 4096 tokens: 48 decode + 7\x512 prefill + 464 mixed; $H_q$64, $H_{kv}$8, $D$128; 1\,GiB cache & 366.2\,G \\
    & \code{llama3\_8b\_decode} & Llama-3.1-8B & 64 decodes, kv $\in[128, 2032]$; $H_q$32, $H_{kv}$8, $D$128 & 1.1\,G \\
    & \code{gemma2\_9b\_hd64} & Gemma-2-9B & 1024 tokens: 16 decode + 3\x256 + 240; $H_q$16, $H_{kv}$8, $D$64 & 3.5\,G \\
\midrule
61p & \code{llama3\_8b\_decode} & Llama-3.1-8B & 64 decodes, kv $\in[128, 2032]$; $H_q$32, $H_{kv}$8 & 1.1\,G \\
    & \code{llama3\_70b\_decode} & Llama-3.1-70B & 64 decodes, kv $\in[256, 3440]$; $H_q$64, $H_{kv}$8 & 4.0\,G \\
    & \code{qwen3\_32b\_decode} & Qwen3-32B & 64 decodes, kv $\in[128, 2512]$; $H_q$64, $H_{kv}$8 & 2.7\,G \\
\midrule
62p & \code{gdn\_small} & GDN & 256 tokens (2 prefill \x 128), 32 slots; $n_{kq}$2, $n_v$8, $d$128, conv 4 & 137.4\,M \\
    & \code{gdn\_prefill\_medium} & GDN & 2048 tokens (4 \x 512), 64 slots & 1.1\,G \\
    & \code{gdn\_prefill\_large} & GDN & 8192 tokens (8 \x 1024), 64 slots & 4.4\,G \\
    & \code{gdn\_decode\_b64} & GDN & 64 decode requests, 64 slots & 34.3\,M \\
    & \code{gdn\_mixed\_decode\_prefill} & GDN & 1056 tokens (32 decode + 2 \x 512) & 566.6\,M \\
\midrule
63p & \code{gdn\_small}, \code{gdn\_prefill\_medium}, \code{gdn\_prefill\_large}, \code{gdn\_decode\_b64}, \code{gdn\_mixed\_decode\_prefill} & GDN & same five batches as 62p, without the convolution & 33.6\,M--4.3\,G \\
\midrule
64p & \code{ce\_small} & Generic & $B$1024, $H$1024, $V$32768 & 68.8\,G \\
    & \code{llama3\_8b} & Llama-3.1-8B & $B$4096, $H$4096, $V$128256 & 4.31\,T \\
    & \code{llama3\_8b\_large} & Llama-3.1-8B & $B$8192, $H$4096, $V$128256 & 8.61\,T \\
    & \code{gemma2\_9b} & Gemma-2-9B & $B$4096, $H$3584, $V$256000 & 7.52\,T \\
    & \code{qwen2\_5\_7b} & Qwen2.5-7B & $B$4096, $H$3584, $V$152064 & 4.47\,T \\
    & \code{deepseek\_v3} & DeepSeek-V3 & $B$4096, $H$7168, $V$129280 & 7.59\,T \\
\midrule
65p & \code{llama3\_70b\_quantized\_\allowbreak splash\_attention} & Llama-3.1-70B-FP8 & $B$4, $S$4096, $H_q$64, $H_{kv}$8, $D$128, FP8 e4m3 + f32 scales & 1.10\,T \\
    & \code{llama3\_8b\_quantized\_\allowbreak splash\_attention} & Llama-3.1-8B-FP8 & $B$4, $S$4096, $H_q$32, $H_{kv}$8, $D$128 & 0.55\,T \\
\bottomrule
\end{tabular}
\end{table}

\FloatBarrier
\section{Workload Interface}
\label{app:interface}

Listing~\ref{lst:interface} shows the interface of a multi-configuration \ltwo{} workload. A candidate kernel file must define \code{workload} with the same positional signature; it may define any helpers and launch any number of Pallas kernels.

\begin{lstlisting}[language=Python, caption={Skeleton of a \ltwo{} \code{baseline.py} (abridged from 55p).}, label={lst:interface}]
CONFIGS = {
    'topk_small':        {..., 'batch_size': 16,  'k': 256,  'q_len': 1,    'kv_len': 1024},
    'pro_decode_k1024':  {..., 'batch_size': 256, 'k': 1024, 'q_len': 1,    'kv_len': 9216},
    'pro_prefill_k1024': {..., 'batch_size': 1,   'k': 1024, 'q_len': 1024, 'kv_len': 8192},
    ...
}
CONFIG = CONFIGS['topk_small']

# Top-k indices are a set per row: compare rows order-independently.
_sort_before_compare = True

def get_flops(config=None): ...

def create_inputs(dtype=jnp.float8_e4m3fn, config=None):
    """Returns (q, indexer_weights, cache_kv, seq_lens, page_indices,
                cu_q_lens, distribution)."""
    ...

def workload(q, indexer_weights, cache_kv, seq_lens, page_indices,
             cu_q_lens, distribution):
    return streamindex_topk(...)   # expert Pallas kernel(s)
\end{lstlisting}

\FloatBarrier
\section{Prompts for \ltwo{} Agents}
\label{app:prompts}

Both configurations receive the same task statement, ``Below is an expert Pallas TPU kernel and its wrapper. Produce a kernel that returns identical outputs for every input configuration listed in the task manifest and runs faster on TPU v6e,'' together with the manifest's configuration list, tolerances, and whether outputs are compared as sets, and the workload's \code{baseline.py}. For the Antigravity baseline this is the entire specification; the agent edits the file and returns it. Under MaxKernel the statement is the user turn that triggers the skill, and everything after it is governed by the released, task-independent skill and subagent prompts described in Section~\ref{sec:maxkernel}. MaxKernel's internal harness reports correctness and timing \emph{per configuration} and names the failing configuration and output tensor when a candidate is wrong, so a kernel that passes the default shape and fails another receives a distinguishable signal.

\end{document}